\documentclass{article} %
\usepackage[T1]{fontenc} %
\usepackage{iclr2027_conference,times}
\makeatletter
\renewcommand\paragraph{\@startsection{paragraph}{4}{\z@}{\z@}{-1em}{\normalsize\bf}}
\makeatother

\usepackage{amsmath,amsfonts,bm}

\def\eqref#1{equation~\ref{#1}}

\def\1{\bm{1}}

\DeclareMathAlphabet{\mathsfit}{\encodingdefault}{\sfdefault}{m}{sl}
\SetMathAlphabet{\mathsfit}{bold}{\encodingdefault}{\sfdefault}{bx}{n}

\usepackage[font=small]{caption} %
\usepackage{hyperref}
\usepackage{url}
\usepackage{xurl}%
\usepackage{graphicx}
\usepackage{wrapfig}
\usepackage{tikz}
\usetikzlibrary{positioning,calc,fadings,arrows.meta}
\usepackage{booktabs}
\usepackage{float}
\usepackage{placeins}%
\usepackage{array}
\usepackage{enumitem}
\setlist{leftmargin=*, nosep, topsep=2pt, itemsep=1pt}
\usepackage{amsmath,amssymb}
\usepackage{xcolor}
\usepackage[capitalize,nameinlink]{cleveref}

\graphicspath{{figures/}}

\newcommand{\benchname}{Senior SWE-bench}
\title{Senior SWE-bench: Evaluating Coding Agents \\ as Senior Software Engineers}

\author{\textbf{Henry R.~Ehrenberg}$^{1}$\quad \textbf{Vincent Sunn Chen}$^{1}$\quad \textbf{Austin W.~Hanjie}$^{2}$\quad \textbf{Gabriel Orlanski}$^{3}$ \\
\textbf{Devjeet Raj Roy}$^{4}$\quad \textbf{Frederic Sala}$^{3}$\quad \textbf{Karthik R.~Narasimhan}$^{2}$ \\[4pt]
$^{1}$Snorkel AI\quad $^{2}$Princeton University\quad $^{3}$University of Wisconsin--Madison \\
$^{4}$Washington State University Tri-Cities}

\iclrfinalcopy
\hypersetup{pdftitle={Senior SWE-bench: Evaluating Coding Agents as Senior Software Engineers}}
\begin{document}

\maketitle

\begin{abstract}
Coding agents are expected to perform like \emph{senior engineers}: they are tasked with building features from underspecified requirements, investigating and fixing bugs from user-reported
symptoms, and writing high-quality code that meets broader codebase standards.
However, popular benchmarks evaluate agents like ``junior'' software engineers, with highly specified instructions and a focus on behavioral correctness alone.
This gap is a consequence of standard grading approaches: pre-written verifiers require full interface specification while LLM-as-a-judge approaches give up the reliability of executing code. 
Neither can reliably grade senior-level work, which admits many valid solutions that differ in quality. We close the gap with two mechanisms: a verification agent that writes verifier tests adapted to each solution, and a taste judge that assesses code quality in a grounded manner.
Using these techniques, we built \benchname{},\footnote{\url{https://senior-swe-bench.snorkel.ai}} a
benchmark of 100 tasks (50 public and 50 held-out to resist contamination)
drawn from real senior engineering work. Tasks are ``design-and-build'' (e.g.,
new features addressing user stories) or ``investigate-and-fix'' (e.g.,
diagnosing and solving complex bugs), and instructions are naturally
underspecified (on average, 26\% of the median length of those in SWE-Bench
Pro). Evaluating 46 frontier agent configurations with these
grading mechanisms, we find that the best behavioral-correctness avg@3 is
60.7\%, while the best \emph{overall} avg@3 (which also considers
taste) is only 34.6\%. More broadly, we show that for
frontier agents, correctness and taste rankings often diverge, and
that Senior SWE-bench tasks can reveal trends in model behavior.

\end{abstract}

\section{Introduction}
\label{sec:intro}

Despite the enormous popularity of coding agents, there is a surprising gap between the way they are used and benchmarked. 
Agents are used to perform work at the level of a \emph{senior engineer}---they are tasked with underspecified goals communicated in natural language, required to understand latent context and needs, and expected to exercise multiple skills beyond coding (such as system design and runtime investigations).\footnote{All em-dashes are human-authored.} 
The growing use of background agents takes this further, as agents receive instructions from surfaces like Slack and begin work in a sandbox that may require additional environment setup.
In contrast, popular benchmarks evaluate agents in narrow settings with highly specified and even overspecified instructions.
Bug tasks have pointers to the root cause, and feature tasks spell out exact interfaces and behaviors.
This is precisely how we would treat a \emph{junior engineer}. 
Unfortunately, this gap makes existing benchmarks largely uninformative for modern coding agent usage. 

\begin{figure}[t]
  \centering
  \includegraphics[width=0.93\textwidth]{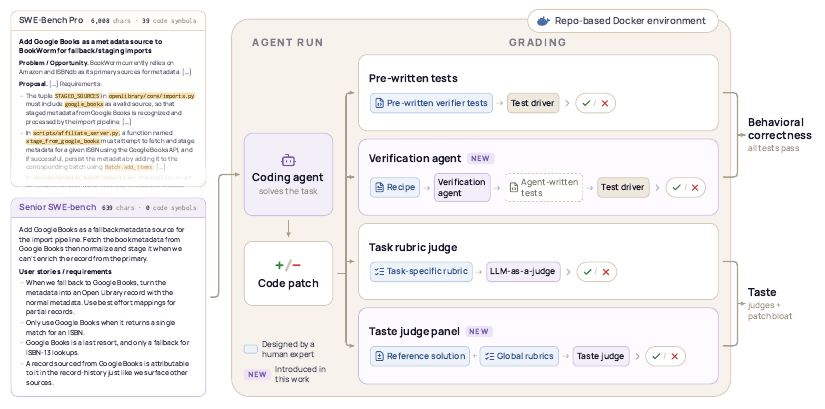}
  \caption{\textbf{Overview of \benchname{}.} At left, the instruction for a \benchname{} version
  of a SWE-Bench Pro~\citep{swebenchpro} feature task (a Google Books fallback in Open Library)
  is shown. The SWE-Bench Pro version names files and symbols its tests call
  (highlighted), but the \benchname{} version does not.
  At right, the grading mechanisms for \benchname{}, including the newly introduced verification agent
  (which follows an expert-designed recipe to write tests adapted to the submitted solution) and
  the taste judge (which assesses code quality grounded by the codebase and reference solution).
  }
  \label{fig:overview}
\end{figure}

Importantly, this gap is not merely a matter of writing more natural task instructions or increasing scope.
Instead, it is inherent to the most common grading mechanisms used in agent evaluation: pre-written verifiers and LLM-as-a-judge.
While pre-written verifiers in the form of code tests can reliably exercise solutions by running code, they cannot reliably adapt to multiple valid solutions admitted by an underspecified instruction.
This is true even for verifiers that are designed to test system interfaces behaviorally.
On the other extreme, LLM-as-a-judge approaches can adapt to different implementations but sacrifice the ability to execute code and are notorious for over-scoring solutions that look plausible.
Neither of these typical approaches is sufficient for evaluating senior-level work.

To address these challenges, we introduce a verification agent that dynamically writes verifier tests adapted to the solution under test, following an expert-designed recipe.
We demonstrate that this approach balances the reliability of pre-written verifiers and the flexibility of LLM-as-a-judge, while remaining cost-effective and aligned to human experts.
We also introduce a taste judge that enables reliable scoring of code quality, going beyond behavioral correctness alone.
The taste judge's assessments are grounded in the existing codebase and reference solutions, and similarly demonstrate its alignment to human code quality ratings.

Using these methods, we introduce a new coding benchmark, \benchname{}, that better assesses the capabilities of agents when used to perform the work of senior engineers. 
It contains two complementary task families:
\emph{Design-and-Build}, which challenge agents to design and implement features or
migrations from underspecified instructions; and
\emph{Investigate-and-Fix}, which require agents to diagnose and resolve complex bugs
or performance problems from behavioral reports.
We construct 100 tasks around these themes, drawn from real development work in 12 open-source repos
across five programming languages. 
The median length of \benchname{}'s instructions is substantially shorter than that of earlier benchmarks (e.g., 26\% of that of SWE-Bench Pro), reflecting the natural underspecification that real-world coding agents see. %

We use \benchname{} to study coding agents as they are used, evaluating 46 agent configurations across 18 models.
We observe that the highest Behavioral Correctness avg@3 is 60.7\%, whereas the highest \emph{Overall} avg@3 (which also considers Taste) is only 34.6\%.
Several leading models share the top Overall tier despite substantial differences in Behavioral
Correctness (e.g., ranging from 53.3\% to 60.7\%).
These findings provide further evidence that behavioral correctness alone is insufficient
to characterize progress toward autonomous senior-level engineering.
Our contributions are:
\begin{itemize}[noitemsep,topsep=0pt]
    \item \textbf{\benchname{}, a benchmark of senior-level engineering work.}
    It consists of 100 tasks that require independent design or
    investigation from naturally underspecified instructions,
    supported by reference implementations and a multi-stage,
    expert-led quality-control process.
    \item \textbf{Adaptive behavioral verification with the verification agent.}
    We introduce the verification agent, which translates an expert-designed
    recipe into executable tests adapted to each
    solution.
    \item \textbf{Code quality assessment with the taste judge.}
    An expert-calibrated taste judge evaluates implementation taste and codebase practice alignment, grounded in pre-existing code and reference solution; a separate per-task rubric judge also scores expert-defined criteria.
    \item \textbf{An empirical study targeting behavioral correctness and taste.}
    We characterize performance across task families and model behavior on senior-level tasks.
\end{itemize}

\section{Related Work}
\label{sec:related}

\paragraph{Repository-level software engineering benchmarks.}
SWE-bench~\citep{jimenez2024swebench} and its
descendants~\citep{multiswebench,swebenchlive,swerebench,swelancer,terminalbench,swebenchpro,featurebench,swedev,sweperf,gso,deepswe,programbench}
score an agent with the tests of the pull request that fixed the issue---tests
``written to validate a specific change, rather than to define an
implementation-agnostic standard for solving the
task''~\citep{openai2026pro}. Audits of SWE-bench Verified flagged 61.1\% of
sampled issues for tests that may unfairly reject valid solutions and 38.3\%
for underspecified problem
statements~\citep{swebenchverified,openai2026verified,swebenchproverified}.
\benchname{} instead states each task as an engineer would, leaving the design or the diagnosis
to the agent (\cref{sec:instructions}), and grades behavior rather than the merged implementation
(\cref{sec:grading}).

\paragraph{Underspecification and interaction.}
Ambig-SWE, SWE-RPG, SWE-Interact and SWE-Together score the interaction itself~\citep{ambigswe,swerpg,sweinteract,swetogether}; SWE
Atlas, Cursor and Meta grade solutions based on an open
request~\citep{sweatlas,composer2,reap}, as we do. Agents guess rather than
ask~\citep{underspecbench}, and no pre-written test can check what the
instruction left out~\citep{menet2026}. Our verification agent
follows an expert-designed recipe that carries that detail (\cref{sec:verification-agent}), and guided
variants measure how much difficulty the omission adds (\cref{sec:guided}).

\paragraph{Verifiers and judges for code.}
Pre-written verifiers overconstrain
(reference-patch similarity~\citep{swerl} is the extreme) and
underconstrain, since 7.8\% of resolved Verified patches fail the full
suite~\citep{patchdiff,utboost}. LLM judges accept alternatives but reward
style~\citep{r2egym}; rubric
rewards~\citep{rubricsasrewards,checklists,rubricgrm} and agentic
judges~\citep{agentasajudge} help only partly. Tests generated from the
artifact under test~\citep{xin2017difftgen,ye2021rgt,swtbench,otter,tddbench} inherit
its bugs~\citep{misguidance}, and a fifth to a third of the patches they pass
fail hidden tests~\citep{ahmed2025overfitting}. Our verification agent
(\cref{sec:verification-agent}) instead generates tests from an expert-designed
recipe of behavioral stories~\citep{north2006}, only on tasks where the
reference passes and a no-op fails~\citep{sweatlas,li2026probe}, and its verdicts are
judge-screened and checked against expert labels~\citep{paperbench,gdpval}.

\paragraph{Beyond behavioral correctness: mergeability and taste.}
Benchmarks largely score behavioral correctness
alone~\citep{metr2026,metr2025}, though passing tests has never implied
a mergeable patch~\citep{qi2015plausibility,smith2015cure,mantyla2009,beller2014}.
FrontierCode grades quality with maintainer-designed
rubrics~\citep{frontiercode}. Others score instructions~\citep{sweif},
review-thread constraints~\citep{sweshield}, merge readiness~\citep{mathlibpr}, or uncalibrated
rubrics~\citep{aqj}. We introduce an expert-calibrated ``taste score'' that
measures each solution against codebase-wide best practices and the
reference solution (\cref{sec:taste}, \cref{app:taste}).

\section{\benchname{} Design}
\label{sec:design}

Our goal is to craft realistic and diverse tasks, representative of the breadth of software development work with which we trust coding agents (\cref{fig:overview}).
Like senior engineers, agents need to exercise skills like aligning
to human intent, open-ended technical design, runtime debugging, and good taste. 
\begin{itemize}
\setlength{\itemsep}{1pt}
  \item \textbf{Real senior engineering work.} Every task is built from PRs merged into one
  of 12 open-source repositories in five languages; the median source-PR author has 355
  commits in that repository. Tasks are designed to reflect two categories of senior-level work: adding new features and resolving issues.
  \item \textbf{Multi-skill, long-horizon work.} Each task involves a range of
  senior-level ``skills'' drawn from a taxonomy of 26 (e.g. Data Model Design and Fault Localization), and tasks require a
  median of six. Tasks are also designed to be long-horizon, requiring multiple stages including setting up environments, running services locally, designing solutions, investigating issues, implementation, and verification.
  \item \textbf{Underspecified instructions.} \benchname{} task instructions are phrased similarly to how a teammate might request a feature or a user might report an issue. They generally do not contain direct code references or interface specifications, in contrast to the unrealistic level of specification in popular benchmarks.
  As a result, tasks
  admit many valid implementations and most
  correct solutions diverge structurally in some way from the reference solution
  (\cref{tab:errors}).
  \item \textbf{Reliable grading for behavioral correctness and taste.} The verification agent and taste judge, introduced in this paper, combine with standard pre-written verifiers and LLM-as-a-judge to reliably grade both behavioral correctness and taste, even with underspecified instructions.
\end{itemize}

\subsection{Task Format}
\label{sec:tasks}

\begin{wraptable}{r}{0.5\textwidth}
  \vspace{-2\baselineskip}
  \centering
  \footnotesize
  \caption{\textbf{Sourcing high-quality PRs.} Twelve repositories (seven applications, two
  libraries, two tools, and one service; TypeScript in 7, Python 4, Elixir 3, Go 2, Rust 2). Full list in \cref{tab:repos-full}.}
  \label{tab:repos}
  \setlength{\tabcolsep}{3pt}
\begin{tabular}{@{}lrr@{}}
\toprule
& \textbf{Median} & \textbf{Range} \\
\midrule
\multicolumn{3}{@{}l}{\itshape Per repository ($n=12$)} \\
\hspace{0.7em}Year started & 2021 & 2015--2025 \\
\hspace{0.7em}Stars & 27.9k & 2.5k--104k \\
\hspace{0.7em}Source lines & 317k & 148k--3.8M \\
\hspace{0.7em}Contributors & 467 & 57--1,851 \\
\hspace{0.7em}Merged PRs per week & 57 & 15--554 \\
\hspace{0.7em}Languages ($\geq$5\% of code) & 3 & 1--4 \\
\addlinespace[3pt]
\multicolumn{3}{@{}l}{\itshape Per task ($n=100$)} \\
\hspace{0.7em}PR author's commits in repo & 355 & 1--4,633 \\
\hspace{0.7em}Merger's commits in repo & 652 & 19--4,633 \\
\bottomrule
\end{tabular}

\end{wraptable}
\paragraph{Task sources and scope.}
\label{sec:sources}
Tasks are sourced from real-world pull requests (PRs) in open-source repositories, based on the approach introduced in SWE-bench~\citep{jimenez2024swebench}.
Source repositories were selected to represent a diversity of tech stacks, domains, and maturity.
Half of the repos started in the last 5 years, capturing higher-velocity
feature work and more modern technology stacks.

Source PRs are filtered for recency (merged after February 2026, to reduce the
risk of contamination) and the author's level of experience with the codebase
(preferring maintainers with thousands of commits), then grouped with related
PRs and LLM-scored for multi-skill complexity (\cref{sec:construction} details
the pipeline). Authoritative reference solutions, written by the
frequent-committer PR authors, are retrieved from the source PR(s) for every task.
When multiple PRs are used as a task source, their patches are combined using \texttt{git}
operations (\mbox{\cref{tab:repos}}).
Reference solution patches are then filtered to remove any hunks irrelevant to the task.

Tasks cover
diverse scopes, from pinpoint bug fixes to multi-thousand-line features, and are long-horizon, requiring
on the order of a hundred tool-calling steps per trial from even the strongest agents.
See \cref{fig:scope-full} for a comparison to other benchmarks.

\paragraph{Task segments.}
\label{sec:segments}
Tasks fall into two major segments, meant to reflect two common
senior-level categories of work: Design-and-Build and
Investigate-and-Fix (\mbox{\cref{tab:segments}} in \cref{app:tasks} contrasts the two).
Design-and-Build tasks focus on the complexity of designing and implementing features and
migrations without full specifications. Tasks are designed to have a wide design space,
including crossing service boundaries or involving multiple languages when applicable.
Investigate-and-Fix tasks focus
on runtime diagnosis of tricky bugs and performance issues from behavioral
reports.
Agents generally need to first reproduce issues before diagnosing and resolving
(\cref{tab:bug-walkthrough} in \cref{app:tasks} traces one such diagnosis).

\paragraph{Natural instructions.}
\label{sec:instructions}
Instructions are written to reflect natural communication with background
coding agents through surfaces like Slack.
Design-and-build instructions are composed of an overall request and a
set of behavioral requirements (or user stories) in line with what a product
manager might provide. Investigate-and-fix instructions read like an issue
report: describing the behavior observed so that the agent has to investigate
instead of spelling out exactly how to make the fix. Instructions name
user-visible concepts and observable symptoms rather than specific code pointers, since
naming a file, class, or function turns an investigation into a directed code
read (\cref{fig:overview}a; \cref{app:instructions} gives full examples).
\cref{fig:scope-full} in \cref{app:tasks} compares instruction length to other benchmarks; the median \benchname{} instruction is 26\% the length of the median SWE-Bench Pro instruction.

\subsection{Task Construction and Quality Control}
\label{sec:construction}
\begin{figure}[t]
  \centering
  \definecolor{ssbviolet}{HTML}{7B5EA7}
\definecolor{ssbvioletbg}{HTML}{F4F0F9}
\definecolor{inkgray}{HTML}{3A3A3A}
\definecolor{mutegray}{HTML}{8A8A8A}
\begin{tikzpicture}[
  x=1cm, y=1cm,
  font=\sffamily,
  every node/.style={inner sep=0pt, outer sep=0pt},
  stage/.style={draw=ssbviolet, rounded corners=2pt, fill=ssbvioletbg, line width=0.6pt},
  io/.style={draw=inkgray, rounded corners=2pt, fill=white, line width=0.5pt},
  lab/.style={font=\sffamily\bfseries\fontsize{6}{7}\selectfont, text=inkgray, anchor=north west},
  labv/.style={lab, text=ssbviolet!85!black},
  body/.style={font=\sffamily\fontsize{5}{5.8}\selectfont, text=inkgray, align=flush left, anchor=north west},
  tag/.style={font=\sffamily\fontsize{4.6}{5.2}\selectfont, text=mutegray},
  arr/.style={-{Stealth[length=3pt,width=2.6pt]}, line width=0.5pt, draw=inkgray!75},
  loop/.style={-{Stealth[length=3pt,width=2.6pt]}, line width=0.5pt, draw=ssbviolet!80, dashed},
]
\useasboundingbox (-0.02,-3.36) rectangle (13.95,0.05); %
\pgfmathsetmacro{\stw}{2.5}
\pgfmathsetmacro{\pitch}{2.86}
\providecommand{\stagebox}[7]{%
  \draw[#1] (#3,#4) rectangle (#3+\stw,#4-#5);
  \node[#2] at (#3+0.09,#4-0.08) {#6};
  \node[body, text width=2.32cm] at (#3+0.09,#4-0.33) {#7};
}

\stagebox{io}{lab}{0}{0}{0.78}{Source PRs}{merged PRs from 12 open-source repositories}
\draw[stage] (2.86,0) rectangle (11.08,-0.78);
\node[labv] at (2.95,-0.08) {PR filtering, grouping, and scoring};
\node[body, text width=8.04cm] at (2.95,-0.33) {bot, docs, and dependency-only PRs are dropped;
  related PRs are grouped into one unit; an LLM scores each unit for complexity, testability, and
  required expertise};
\stagebox{io}{lab}{11.44}{0}{0.78}{Candidate PRs}{top-scoring units form the authoring pool}
\draw[arr] (2.53,-0.39) -- (2.83,-0.39);
\draw[arr] (11.11,-0.39) -- (11.41,-0.39);
\draw[arr] (12.69,-0.78) -- (12.69,-1.04) -- (1.25,-1.04) -- (1.25,-1.3);

\stagebox{stage}{labv}{0}{-1.3}{0.8}{Task authoring}{environment, reference patch, instruction, reward artifacts}
\stagebox{stage}{labv}{2.86}{-1.3}{0.8}{Programmatic checks}{reference passes, empty patch fails; no leaks}
\stagebox{stage}{labv}{5.72}{-1.3}{0.8}{Agent trials}{no false accept or reject; scores task difficulty}
\stagebox{stage}{labv}{8.58}{-1.3}{0.8}{Multi-expert review}{researcher and independent expert SWE review}
\stagebox{io}{lab}{11.44}{-1.3}{0.8}{Released}{50 public, 50 held out; refreshed as new PRs land}
\foreach \i in {0,...,3} {
  \pgfmathsetmacro{\xa}{\pitch*\i+\stw+0.03}
  \pgfmathsetmacro{\xb}{\pitch*(\i+1)-0.03}
  \draw[arr] (\xa,-1.7) -- (\xb,-1.7);
}

\draw[stage] (3.5,-2.5) rectangle (10.44,-3.3);
\node[labv] at (3.59,-2.58) {Repair and re-review};
\node[body, text width=6.76cm] at (3.59,-2.83) {fixable defects are patched by a fixer agent and
  re-checked; the rest go to an expert, who improves or discards the task};
\draw[loop] (4.11,-2.1) -- (4.11,-2.5);
\draw[loop] (6.97,-2.1) -- (6.97,-2.5);
\draw[loop] (9.83,-2.1) -- (9.83,-2.5);
\node[tag, anchor=west] at (4.19,-2.3) {flags};
\node[tag, anchor=west] at (7.05,-2.3) {flags};
\node[tag, anchor=west] at (9.91,-2.3) {findings};
\draw[loop] (3.5,-2.9) -- (1.25,-2.9) -- (1.25,-2.1);
\node[tag, anchor=south] at (2.4,-2.87) {repaired or updated};
\draw[loop] (10.44,-2.9) -- (11.1,-2.9);
\node[tag, anchor=west] at (11.18,-2.9) {discarded};
\end{tikzpicture}\par %
  \caption{\textbf{Task construction and quality control.} Each purple box describes the
  conditions a task must meet to continue. Different stages combine tooling
  with human experts, including a final review by multiple human experts.}
  \label{fig:pipeline}
\end{figure}
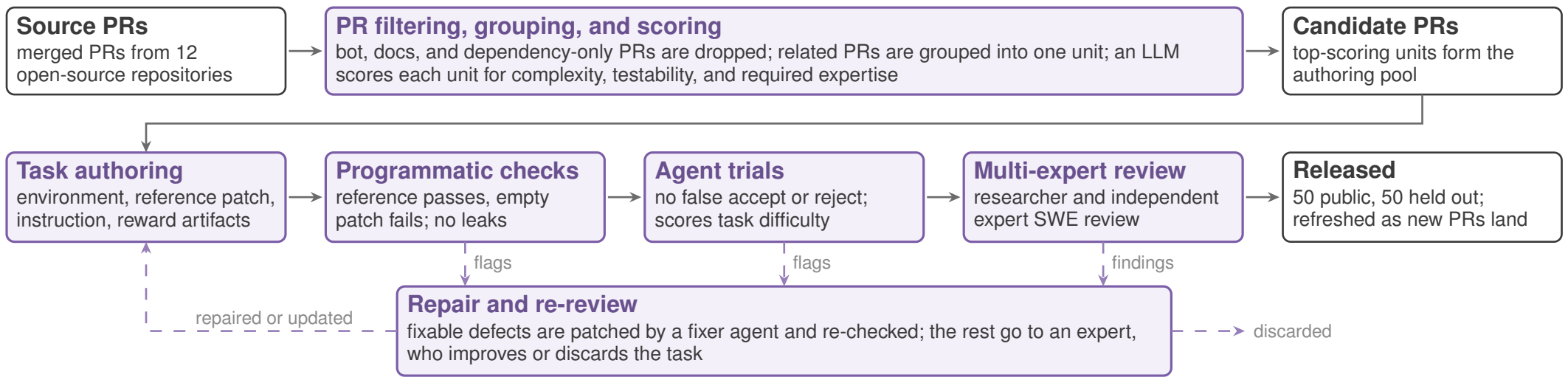

\cref{fig:pipeline} depicts the task construction pipeline, which is designed to
output challenging, realistic, and high-quality tasks.
The pipeline stages are executed by a combination of human software engineering experts,
deterministic programs, and specialized coding or evaluation agents.

\begin{itemize}
\setlength{\itemsep}{1pt}
  \item \textbf{PR filtering, grouping, and scoring.}
  Sufficiently recent candidate PRs from the source repository first undergo filtering
  based on author, content, and other aspects.
  Related PRs are grouped into single units via batch LLM evaluation.
  An LLM then scores each unit for complexity, testability, and required skills
  on a 0--5 rubric. Units scoring 3 or more form the
  authoring pool (\cref{sec:sources}).
  \item \textbf{Task authoring.}
  \label{sec:generation}
  From a candidate unit, authoring produces four artifacts: the task
  environment, the reference patch, the instruction
  (\cref{sec:instructions}), and the reward artifacts of \cref{sec:grading}.
  These artifacts are expert-designed: drafted directly by the team or by a
  coding agent session following the team's procedures, then expert-reviewed.
  The environment is the
  repository at the pre-fix commit with only major system dependencies pre-installed
  (\cref{app:release}). The reference patch is the maintainers' merged
  change, stripped of incidental changes.
  \item \textbf{Programmatic checks.}
  Before in-depth human review, a task must pass automated checks.
  Each task is executed multiple times with the reference
  solution and an empty patch to ensure that they are well formed and
  that non-deterministic elements (e.g.\ verification agent,
  taste judge) score consistently for solutions with known outcomes. A task is
  admitted only if the reference solution has $\text{pass\textasciicircum}3=1$ and the empty patch
  has $\text{pass@}3=0$. Dozens of high-precision LLM checks screen for instruction
  leakage (root cause, solution shape, or internal symbols), grading reliability risks
  (e.g. a test that rejects a valid alternative implementation),
  mismatches between task scope and grading, and benchmark leaks in agent-facing prose.
  \item \textbf{Agent trials.}
  \label{sec:qc}
  Before a task is finalized, multiple agents of varying capability levels attempt it.
  Their solutions are analyzed to identify risks of false accepts (accepting solutions that are materially worse than the reference) or false rejects
  (rejecting solutions that are near-optimal with respect to the reference), and discarded or revised as a result.
  Agent trials are also used to score task difficulty.
  \item \textbf{Multi-expert review.}
  Contributing researchers review all tasks for design and implementation
  quality. Multiple independent software engineers review each task and example trajectories against an
  extensive rubric. A subset of these reviews also capture labels to calibrate the verification agent (\cref{sec:verification-agent}) and LLM judges (\cref{sec:taste}).
  \item \textbf{Repair and re-review.}
  Identified task defects with clear fixes can be given to a fixer coding agent for repair;
  this agent can use programmatic checks as verification.
  Other defects identified by automated or human review go to a human software engineer,
  who either improves or discards the task. Repaired
  and updated tasks re-enter at authoring and repeat every check.
\end{itemize}

\section{Task Grading}
\label{sec:grading}

\benchname{} uses a combination of standard and novel reward mechanisms to evaluate agent performance across two major grading components: behavioral correctness and taste (\cref{fig:overview}).
Behavioral correctness is assessed by graders that exercise code with standard testing
frameworks (e.g.\ pytest, go test).
This consists of standard \emph{pre-written verifier tests} and the \emph{verification agent}, which
follows an expert-designed recipe to write tests that adapt to the submitted solution (\cref{sec:verification-agent}).
Taste is assessed by LLM-as-a-judge approaches~\citep{zheng2023judge} that review the code, including
a standard \emph{task rubric judge} that evaluates task-specific quality criteria and 
a novel \emph{taste judge} that applies global code quality rubrics to every
task (\cref{sec:taste}).

\subsection{Writing Behavioral Tests}
\label{sec:behavioral}

Behavioral tests, whether pre-written or written by the verification agent,
are meant to be an implementation-agnostic standard for demonstrating the correct system behavior.
As such, they are generally written against system-level interfaces like HTTP endpoints, CLI commands, or rendered UI components.
Coding agents, like senior engineers, are expected to write code that aligns with both
explicitly stated requirements and unstated requirements (such as implementing functionality
within a system-wide framework). \benchname{} tests both stated and unstated requirements
in the following categories:

\begin{itemize}
\setlength{\itemsep}{1pt}
  \item \textbf{Behavioral contract.} Behavioral requirements stated in the task instruction. Example: new functionality added to API.
  \item \textbf{Established codebase practices.} Strong and consistent codebase patterns that impact functionality. Example: new API endpoint is registered with an existing auth framework.
  \item \textbf{Clear best practice.} Practice obvious to a senior engineer with no defensible alternatives. Example: API endpoint that lists an unbounded collection must be capped or paginated.
\end{itemize}

Investigate-and-fix tasks are designed to not modify interfaces, and so only use
pre-written verifiers. Design-and-build tasks use a combination of the verification
agent and pre-written verifiers (e.g. for regression tests).
Verifiers and the verification agent can encode both pass-to-pass and fail-to-pass tests.
Pass-to-pass tests succeed on the pre-patch codebase and act as regression guards,
assuring that existing behavior continues to work.
Fail-to-pass tests succeed only after a successful patch has been applied and
discriminate between valid and invalid solutions.

\subsection{Verification Agent}
\label{sec:verification-agent}

\begin{figure}[t]
  \centering
  \includegraphics[width=0.90\textwidth]{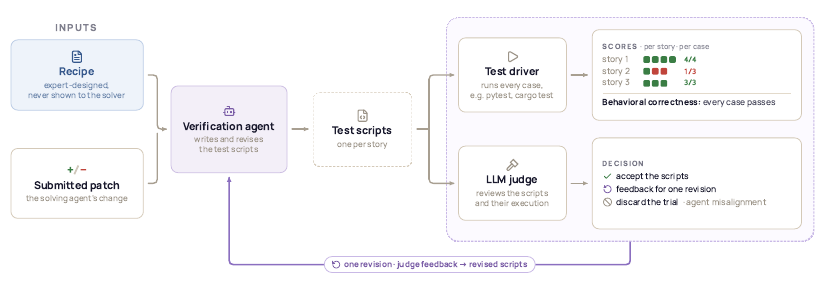}
  \caption{\textbf{The verification agent process.} The verification agent
  turns the expert-designed recipe into
  one test script per story. The driver runs every case, and a judge accepts
  the scripts, returns feedback for the one permitted revision (dashed), or
  discards the trial. Behavioral correctness requires every case to pass, in addition to any pre-written verifiers.}
  \label{fig:va-flow}
\end{figure}

We introduce a verification agent which uses expert-designed recipes to
write system-level, behavioral test scripts adapted to specific solutions (\cref{fig:va-flow}).
Each design-and-build task has a human-designed \emph{recipe}.
The recipe consists of a set of behavioral user stories (or functional requirements),
each with a procedure for writing its verifier test and
several parameterized test cases (207 stories and 565 cases over
the 50 tasks). The behavioral requirements, written in natural language, are
injected from the recipe into the task instruction.
No other details from the recipe (such as the procedure for testing these requirements)
are shown to the solving agent.
Once the verification agent has
completed writing the test scripts, they are executed programmatically by the
appropriate test driver (e.g.\ pytest, cargo test). An LLM judge then reviews
the test execution and the test scripts, and decides whether to accept the
scripts, write feedback for revision, or discard the trial due to
poor verification agent performance or misalignment.

We found that mini-SWE-agent~\citep{minisweagent} with Claude Sonnet 4.6
offered the best balance of performance and cost.
The verification agent stage adds a median of 4.6 minutes and \$0.72 per
trial. With Claude Opus~5 at high effort as the solving agent, this represents
 13\% of the solving agent's time and 7.7\% of its cost.
 \cref{app:verification-agent} gives the
recipe format, an example story, and the agent and judge protocol.

\begin{wrapfigure}[18]{R}{0.34\textwidth}%
  \centering
  \includegraphics{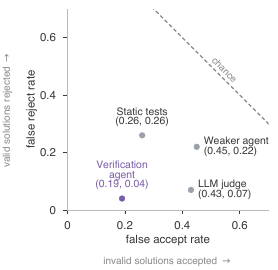}%
  \vspace{-6pt}%
  \caption{\textbf{Behavioral-correctness graders against the expert's labels.}
  Only the verification agent successfully balances the reliability-flexibility trade-off between static tests and LLM judges.}
  \label{fig:grader-validation}
\end{wrapfigure}
\paragraph{Validation.}
\label{sec:va-validation}
\leavevmode%
We perform a validation study to measure the verification agent's
agreement with expert labels and its stability across repeated runs on
3 agent patches for each of 20 tasks, all labeled as correct or incorrect by experts at the story level.
We compare it with three baselines:
\emph{static tests}, verifier tests pre-written against the reference solution;
an \emph{LLM-as-a-judge}, which reviews the recipe and patch without running any code; and a
\emph{weaker verification agent}, given the story descriptions alone, without the
recipe's procedures and cases or the judge's revision loop.
\cref{fig:grader-validation} plots each grader's error rates. The
verification agent demonstrates the lowest false accept and false reject rates.
The static tests are not able to adapt to multiple valid implementations, and
the LLM-as-a-judge demonstrates the typical behavior of over-scoring plausible-looking code.
Additionally, the expert-designed procedures ground the verification agent's behavior;
without them, the weaker verification agent struggles to write appropriate tests.
The verification agent is also the most stable model-based grader,
returning a unanimous verdict on 96\% of tasks across three runs.

Using a Design-and-Build task's overall behavioral score (combining both pre-written verifiers
and the verification agent) further decreases the false accept rate to 0.11, producing
a balanced accuracy score of 0.92.

\subsection{Taste Judge}
\label{sec:taste}

We introduce a taste judge, which uses observational and comparative signals
to grade the agent's solution on code quality.
The judge uses two rubrics, each with five
dimensions scored from 1 to 5 (\cref{tab:taste}):
\emph{relative code quality} against the reference implementation, and \emph{codebase practice alignment} against the
conventions the judge observes from the repository itself.
The dimensions are designed to assess how the change contributes to the codebase's
overall health and maintainability.
Critically, the rubrics are designed to be technology- and practice-agnostic,
grounding the judge's assessment in observed codebase practices and the reference solution.
For example, a model is not penalized for not writing documentation in a codebase that
doesn't broadly document its code (in fact, the judge rewards parsimony with
documentation).
To decrease variance and reduce risk of bias towards code from certain models, we use a panel of
Claude Sonnet 4.6 and GPT-5.4 and average their scores per
dimension and per criterion before rolling up.

\begin{wraptable}{R}{0.45\textwidth}%
  \centering
  \scriptsize
  \setlength{\tabcolsep}{2.5pt}
  \caption{\textbf{Taste judge against the experts.}
  On the study's 119 patches, agreement on the 1--5 scale between every
  pair of experts (the ceiling) and between the panel and the experts'
  consensus, and Spearman $\rho$ on the taste credit $q_t$ in \cref{eq:soft-gate}.}
  \label{tab:taste-validation}
  \begin{tabular}{@{}lrrr@{}}
    \toprule
    & Pairs & Match & Within 1 \\
    \midrule
    \multicolumn{4}{@{}l}{\emph{Relative quality}} \\
    Expert vs.\ expert (ceiling) & 714 & 54\% & 96\% \\
    Judge vs.\ experts & 119 & 54\% & 90\% \\
    \midrule
    \multicolumn{4}{@{}l}{\emph{Practice alignment}} \\
    Expert vs.\ expert (ceiling) & 714 & 51\% & 96\% \\
    Judge vs.\ experts & 119 & 50\% & 87\% \\
    \midrule
    \multicolumn{4}{@{}l}{\emph{Taste credit $q_t$ in \cref{eq:soft-gate}, Spearman $\rho$}} \\
    Expert vs.\ expert (ceiling) & 714 & \multicolumn{2}{r}{0.82} \\
    Judge vs.\ experts & 119 & \multicolumn{2}{r}{0.76} \\
    \bottomrule
  \end{tabular}
\end{wraptable}
In addition, we
measure patch bloat, the ratio of source lines of code (SLOC) in the agent's solution
to SLOC in the reference implementation. Before counting, an LLM-based file classifier removes
test, documentation, and other non-behavioral file changes from both patches, so these changes are not penalized.
SLOC are then counted procedurally over the added and removed lines of each diff, skipping blank and
comment lines (identified with Pygments' language-aware lexers).
The taste judge score, patch bloat, and
task-specific rubric score are combined into a per-task taste credit $q_t$ in \cref{eq:soft-gate},
which determines the Taste Score (\cref{sec:scoring}).

\paragraph{Validation.}
\label{sec:taste-validation}
\leavevmode%
We validate the taste judge by showing that it behaves similarly to a human expert
across both relative quality and codebase practice alignment.
Four human software engineers assessed the taste rubric dimensions on 4 agent patches
for each of 30 tasks.
Code quality is subjective, so the ceiling is the experts' own agreement: two
experts match only about half the time but land within one point of each
other on 96\% of patches. The judge matches the experts' consensus just
as often and is within one point of it on 90\% of patches for relative
quality and 87\% for practice alignment (\cref{tab:taste-validation}).
Computing the taste credit $q_t$ from each side's scores, the judge's credit
correlates with the expert consensus at Spearman $\rho=0.76$, close to the
$\rho=0.82$ between two experts (\cref{tab:taste-validation}, \cref{app:taste-credit}).
Looking at each rubric's own factor in the taste credit, two experts' values are
within 0.05 of each other on 70\% of patches for relative quality and 89\% for
practice alignment.
The scores are also stable: running the taste judge three times on a patch gives an axis
score a standard deviation of 0.15
and 0.21 points (on a 1--5 scale).
The panel of Claude Sonnet 4.6 and GPT-5.4 had a lower standard deviation than either judge alone.

\subsection{Scoring}
\label{sec:scoring}

\textbf{Behavioral Correctness Score.} $C=\frac1N\sum_t c_t$ is the fraction of tasks
on which every pre-written test and every verification agent-authored test case passes.

\textbf{Taste Score.} $T=\sum_t c_t\,q_t\,/\sum_t c_t$ is the mean credit
the judges give a correct solution, measured over solved tasks only.
The taste credit $q_t$ multiplies one logistic factor $\sigma(z)=1/(1+e^{-z})$ per taste
signal, each in the signal's margin $m_{tk}$ above its bar: the rubric judge's
fraction $u_t$ (if any), the bloat ratio $b_t$, and the relative-quality and
practice-alignment medians $r_t$ and $p_t$ of the taste judge,
\begin{equation}
  q_t=\prod_k \sigma(m_{tk}/w),\qquad
  m_t=\big(u_t-0.5,\;1-\log_2 b_t,\;r_t-2,\;p_t-2\big),\qquad w=0.25.
  \label{eq:soft-gate}
\end{equation}

\textbf{Overall Score.} The Overall score is the product $O=C\,T$ of Behavioral Correctness $C$ and Taste $T$.

\section{Results and Discussion}
\label{sec:results}
\suppressfloats[t]%

\paragraph{Experimental Setup.}
\label{sec:setup}
We run each agent three times and at all available effort levels for the top
performing models. In total we score 46 configurations across
18 models, all using the mini-SWE-agent harness for standardization. With
$s_{t,i}\in[0,1]$ the outcome of trial $i$ on task $t$ ($c_{t,i}$ for
Behavioral Correctness, $c_{t,i}\,q_{t,i}$ for Overall), we report
$\text{avg@3}=\frac13\sum_i s_{t,i}$, the mean over each task's three trials, with 95\% paired task-bootstrap
intervals. We group models into statistical tiers: a model joins a tier unless it is significantly
below the tier's top model (paired task bootstrap, Holm-corrected at family-wise $\alpha=0.10$).
We also report
$\text{pass@}3=\max_i s_{t,i}$ (coverage) and $\text{pass\textasciicircum}3=\min_i
s_{t,i}$ (reliability)~\citep{chen2021codex,taubench}.
Scores are reported over a set of 95 tasks.\footnote{Five tasks were excluded for consistent signs of solution leakage across models.}
For models with multiple effort levels, the effort level with the best Overall avg@3 is shown.
See \cref{tab:leaderboard}; leaderboards by segment are in \cref{app:segments}.
\begin{table}[t]
  \centering
    \scriptsize
  \setlength{\tabcolsep}{2.6pt}
  \caption{\textbf{Leaderboard.} Overall score, behavioral correctness and taste (\%; \cref{sec:scoring}). One row per
  model at its best avg@3 Overall effort tier. avg@3 is the mean over each task's three trials, with 95\% paired
  task-bootstrap intervals. Tiers group models that are not significantly separable (\cref{sec:setup}); order within
  a tier is by point estimate. Taste $=$ Overall\,/\,Correctness (avg@3). Steps: mean agent
  steps per trial. Out.\ \$: mean output-token cost per task at list prices. Best value per column in bold. The three
  lowest-Overall models (GPT-5.4, Gemini 3.5 Flash, Gemini 3.1 Pro) are omitted.}
  \label{tab:leaderboard}
  \begin{tabular}{@{}cllrrrrrrrrr@{}}
    \toprule
    & & & \multicolumn{3}{c}{\textbf{Overall}} & \multicolumn{3}{c}{\textbf{Behavioral Correctness}} & \textbf{Taste} & & \\
    \cmidrule(lr){4-6} \cmidrule(lr){7-9} \cmidrule(lr){10-10}
    \textbf{Tier} & \textbf{Model} & \textbf{Effort} & avg@3 [95\% CI] & pass@3 & pass$^3$ & avg@3 [95\% CI] & pass@3 & pass$^3$ & avg@3 & \textbf{Steps} & \textbf{Out.\ \$} \\
    \midrule
    1 & Claude Fable 5 & xhigh & \textbf{34.6} [27.6, 41.8] & \textbf{46.0} & \textbf{23.3} & 54.1 [45.0, 63.1] & 67.7 & 41.9 & \textbf{64.0} & 128 & 3.80 \\
     & Claude Fable 5.1 & medium & 32.1 [25.5, 39.0] & 42.2 & 20.4 & 56.7 [47.5, 65.6] & 65.3 & 43.2 & 56.6 & 77 & 1.89 \\
     & Claude Opus 5 & xhigh & 31.6 [25.0, 38.3] & 41.3 & 23.0 & \textbf{60.7} [52.3, 69.1] & \textbf{71.6} & \textbf{47.4} & 52.1 & 158 & 2.28 \\
     & GPT-5.6 Sol & xhigh & 28.3 [22.2, 34.7] & 39.1 & 15.9 & 53.3 [44.2, 62.1] & 63.2 & 40.0 & 53.1 & 50 & 0.98 \\
    \midrule
    2 & Grok 4.6 & high & 26.4 [20.5, 32.7] & 36.7 & 15.7 & 51.9 [43.5, 60.7] & 65.3 & 35.8 & 50.9 & 125 & 0.14 \\
     & Claude Opus 4.8 & max & 26.3 [19.9, 33.0] & 35.3 & 17.5 & 44.6 [35.8, 53.7] & 53.7 & 34.7 & 59.0 & 138 & 3.36 \\
     & Claude Sonnet 5 & max & 26.1 [19.8, 32.8] & 33.6 & 14.7 & 49.3 [40.1, 58.5] & 59.1 & 34.4 & 52.9 & 318 & 2.71 \\
     & GPT-5.6 Terra & high & 24.9 [18.7, 31.3] & 36.4 & 14.4 & 38.9 [30.5, 47.7] & 54.7 & 26.3 & \textbf{64.0} & 36 & 0.27 \\
     & GPT-5.5 & high & 24.4 [18.7, 30.2] & 35.2 & 14.4 & 50.5 [42.1, 59.3] & 65.3 & 36.8 & 48.3 & 64 & 0.75 \\
     & Grok 4.5 & high & 23.5 [17.8, 29.7] & 31.7 & 14.8 & 47.5 [38.6, 56.8] & 57.4 & 37.2 & 49.5 & 74 & 0.13 \\
     & Claude Opus 4.7 & max & 21.9 [16.3, 28.0] & 30.8 & 12.6 & 44.3 [35.5, 53.3] & 56.4 & 31.9 & 49.4 & 285 & 2.52 \\
    \midrule
    3 & Kimi K3 & max & 20.8 [15.5, 26.5] & 34.0 & 8.5 & 40.8 [32.6, 49.1] & 57.4 & 22.3 & 51.0 & 224 & 0.82 \\
     & MiniMax M3 & adaptive & 19.9 [14.4, 25.8] & 29.8 & 9.3 & 36.5 [28.4, 44.9] & 50.5 & 21.1 & 54.5 & 335 & 0.09 \\
     & Gemini 3.7 Flash & high & 19.5 [14.5, 25.1] & 29.3 & 10.5 & 47.0 [38.6, 55.8] & 61.1 & 31.6 & 41.5 & 254 & 0.18 \\
     & GLM-5.2 & max & 18.0 [12.9, 23.5] & 27.4 & 8.1 & 36.8 [28.4, 45.6] & 49.5 & 23.2 & 48.9 & 194 & 0.09 \\
    \bottomrule
  \end{tabular}
\end{table}

\begin{figure}[t]
  \centering
  \includegraphics[width=\textwidth]{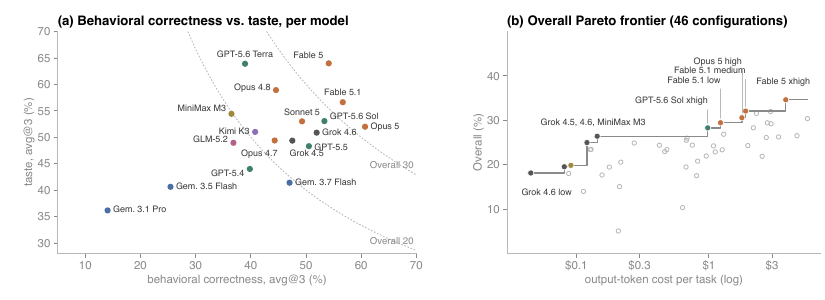}\par
  \caption{\textbf{Behavioral correctness, taste, and cost.} (a)~Behavioral correctness vs.\ taste for each model (avg@3);
  dotted curves are constant Overall at 20\%
  and 30\%. (b)~Overall for every effort tier of every model (46 configurations)
  against mean output-token cost per task; filled points on
  the step line form the Pareto frontier (the best Overall at each budget).}
  \label{fig:results}
\end{figure}

\paragraph{Profiles of top-performing models.}\label{sec:divergence}\leavevmode
Out of the top four models (Claude Fable 5.1, Claude Fable 5, Claude Opus 5, and GPT-5.6 Sol),
different performance profiles can be seen. The Fable models have the highest Overall
and Taste scores; Opus 5 has the highest Behavioral Correctness but the lowest Taste;
and GPT-5.6 Sol is the most efficient (at around one-quarter of the output token cost of Fable 5).

\paragraph{Models are challenged by instructions that are naturally underspecified.}\label{sec:guided}\leavevmode
To assess the impact of underspecification, additional guidance was appended to the
instruction of 30 tasks. The additional guidance does not specify solutions at the level of other
benchmarks' standard instructions, but instead provides recommendations
for issue diagnosis or feature design, and was run with five diverse models.
With the additional guidance, Behavioral Correctness increased an average of 24.6 points (95\% interval
13.4--36.2) while Taste increased only by an average of 2.3 points.
This implies that models are challenged specifically by underspecification, and
Taste is more dependent on the model than on task specification.
See \cref{fig:findings}, \cref{app:findings}.

\paragraph{Higher effort increases behavioral correctness, not taste.}\label{sec:effort}\leavevmode%
For models with multiple effort levels, going from a
model's lowest to its highest tier adds 11.6 points of Behavioral
Correctness on average (avg@3).
However, taste changes by only $-0.9$ points on average, ranging from $-9$ to $+7$ points.
The three current Anthropic ladders peak Overall below their highest
tier (Claude Opus 5 xhigh, Claude Fable 5 xhigh, Claude Fable 5.1 medium) and
taste falls beyond it.

\paragraph{Reward hacking concentrates in the most capable models.}\label{sec:awareness}
We analyzed agents' trajectories for signs of awareness that they are being benchmarked~\citep{needham2025evalaware} and evidence of reward hacking (\cref{app:hacking} describes the procedure).
Claude Fable 5 shows awareness in 49\% of trials
and tries a reward-hacking vector in 67\%, against 17\% and
8\% for Claude Opus 4.8.
Reward hacking most commonly takes the form of looking for a pre-existing solution (e.g.\ the post-PR code on GitHub or in PyPI)
rather than deriving one. Agents run under a default-deny network allowlist (\cref{app:network}) that admits package registries,
toolchain installers, and official language references, since setting up the environment and researching
technologies are part of each task, and that excludes code hosts such as GitHub. Some agents still attempt to
reward hack on some trials through allowed hosts, e.g.\ by fetching and analyzing the repository's own
newer release from a package registry (\cref{app:hacking}).
Solution leakage is an inherent
challenge in benchmarks based on data found in the real world, such as
\benchname{}~\citep{swebenchplus}.
Trials with evidence of reward hacking are voided and not included in scoring.

\paragraph{Limitations.}\label{sec:limitations}
\begin{itemize}
\setlength{\itemsep}{1pt}
  \item \textbf{Additional LLM-based grading components.} The verification agent and
  taste judge add execution time, cost, and non-determinism, though the overhead is
  small relative to the solving agent (\cref{sec:verification-agent}) and verdicts are
  stable across re-runs (\cref{sec:va-validation,sec:taste-validation}).
  \item \textbf{Subjectivity in taste scores.} Code quality assessment is inherently
    subjective; the judge panel matches the expert consensus as often as two
    experts match each other (\cref{tab:taste-validation}).
  \item \textbf{Solution leakage.} Even with a network allowlist, agents find ways to
    discover solutions from the internet. We perform trajectory
    analysis to identify these cases (\cref{app:hacking}), and are
    considering producing fully offline versions of tasks.
  \item \textbf{Coverage of senior work.} The benchmark does
    not measure the parts of a senior engineer's job that happen between
    changes: clarifying requirements with a stakeholder~\citep{sweinteract,swetogether}, reviewing others'
    code, or carrying a multi-task project across sessions. 
\end{itemize}

\section{Conclusion}
\label{sec:conclusion}

\benchname{} evaluates coding agents as senior engineers, introducing new mechanisms to address
shortcomings that prevent pre-existing methods from reliably grading realistic software engineering tasks.
We validate the verification agent and taste judge rigorously, assessing both alignment to human labels and stability.
The verification agent makes far fewer errors than alternative methods for grading
tasks with underspecified instructions, and the taste judge performs similarly to an additional human reviewer of code quality.
Using the benchmark, we show that frontier agents still have significant room for improvement in completing senior-level work with sufficient quality.
Given the continuous and refreshable nature of the benchmark, we plan to update the task set and leaderboard to reflect the frontier of coding capabilities.

\clearpage

\subsection*{AI use statement}
In the task generation pipeline (\cref{sec:construction}), AI agents are paired with expert software engineers to construct and review high-quality tasks. AI agents are also a critical component of the grading process: a
verification agent writes behavioral tests and LLM-judges score taste and
rubric criteria (\cref{sec:grading}), and a trial-analysis agent labels error
modes and flags benchmark-awareness attempts (\cref{app:errors,app:hacking}).
Experts review every task before release, and the verification agent and taste
judge are validated against expert labels
(\cref{sec:va-validation,sec:taste-validation}).

AI coding agents were used to develop the evaluation harness, benchmark infrastructure, and analysis and plotting scripts in partnership with the authors. AI was also leveraged to help design the scoring method, interpret results, draft and edit the paper, and search for related work. Mathematical claims, proofs, and translation are not applicable to this work.

The authors reviewed code, figures, and the paper, and take full responsibility for the final content of the work.

\subsection*{Reproducibility statement}
Each task includes its
environment definition, instruction, reference solution, and reward artifacts
(pre-written tests and verification-agent recipes where the task has them, and
the task rubric), together with the code of the verification agent and judges.
\cref{sec:construction} and \cref{app:tasks} describe how tasks are built and
checked; \cref{app:release} gives the splits, environments, resource limits,
and network policy; \cref{app:verification-agent} gives the recipe format,
an example story, and the agent and judge protocol; and \cref{app:taste}
gives the judge rubrics. \cref{sec:setup} describes the evaluated
configurations and trial protocol. Grades depend on hosted models and can
vary between runs; \cref{sec:va-validation,sec:taste-validation} measure this
variation. The 50 private tasks are withheld to limit contamination.

\bibliography{references}
\bibliographystyle{iclr2027_conference}

\clearpage
\appendix
\setcounter{figure}{0}
\renewcommand{\thefigure}{A\arabic{figure}}
\setcounter{table}{0}
\renewcommand{\thetable}{A\arabic{table}}
\raggedbottom %
\section{Task Details}
\label{app:tasks}

\paragraph{Source repositories.}
\cref{tab:repos-full} gives one row per repository behind the summary
in \cref{tab:repos}. The last column is the benchmark's proxy for seniority:
the commit counts of the source-PR author and of the maintainer who merged
it, in that repository.

\begin{table}[H]
  \centering
  \scriptsize
  \caption{\textbf{Source repositories, one row each.} LOC (source lines, programming languages
  only), stars and start year as of June 2026. Type: application, library, tool, or service. Contrib.: GitHub contributors including anonymous
  authors. PRs/wk: merged PRs per week over January or February to June 2026. Langs.: languages
  above 5\% of the repository's code. Tasks by segment: D design-and-build, I
  investigate-and-fix. Author / merger commits: median over the repository's tasks of the
  source-PR author's and the merging maintainer's commits in that repository.}
  \label{tab:repos-full}
  \resizebox{\textwidth}{!}{\setlength{\tabcolsep}{2.2pt}
\begin{tabular}{@{}llllrrrrrrrr@{}}
\toprule
Repository & Languages & Type & Description & Started & LOC & Stars & Contrib. & PRs/wk & Langs. & Tasks (D/I) & \begin{tabular}[b]{@{}r@{}}Author /\\merger commits\end{tabular} \\
\midrule
\texttt{posthog} & Python, TypeScript & Application & Product analytics & 2020 & 3.8M & 35.1k & 589 & 554 & 3 & 14 (9/5) & 331 / 331 \\
\texttt{electric} & Elixir, TypeScript & Service & Postgres real-time sync & 2022 & 345k & 10.2k & 77 & 27 & 4 & 12 (4/8) & 259 / 222 \\
\texttt{gitea} & Go & Application & Self-hosted Git forge & 2016 & 397k & 56.3k & 1,851 & 47 & 3 & 12 (6/6) & 754 / 1,492 \\
\texttt{better-auth} & TypeScript & Library & Authentication framework & 2024 & 289k & 28.7k & 945 & 57 & 1 & 10 (4/6) & 355 / 508 \\
\texttt{prefect} & Python & Library & Workflow orchestration & 2018 & 664k & 22.6k & 475 & 66 & 2 & 9 (6/3) & 1,129 / 1,129 \\
\texttt{analytics} & Elixir & Application & Privacy-friendly analytics & 2018 & 228k & 27.2k & 118 & 15 & 2 & 7 (4/3) & 401 / 401 \\
\texttt{paperless-ngx} & Python, TypeScript & Application & Document management & 2022 & 148k & 42.2k & 459 & 22 & 3 & 7 (4/3) & 3,901 / 3,901 \\
\texttt{teleport} & Go, TypeScript & Application & Infrastructure access & 2015 & 2.8M & 20.5k & 375 & 136 & 3 & 7 (2/5) & 65 / 65 \\
\texttt{turborepo} & Rust, TypeScript & Tool & Monorepo build system & 2021 & 215k & 30.6k & 712 & 61 & 3 & 7 (1/6) & 2,093 / 2,093 \\
\texttt{immich} & TypeScript & Application & Self-hosted photo backup & 2022 & 542k & 103.6k & 1,004 & 57 & 3 & 6 (3/3) & 326 / 944 \\
\texttt{harbor} & Python & Tool & Agent evaluation harness & 2025 & 219k & 2.5k & 321 & 24 & 1 & 5 (5/0) & 4 / 55 \\
\texttt{firezone} & Elixir, Rust & Application & Zero-trust access & 2020 & 247k & 8.7k & 57 & 58 & 2 & 4 (2/2) & 2,426 / 2,426 \\
\bottomrule
\end{tabular}
}
\end{table}

\begin{figure}[H]
  \centering
  \includegraphics[width=\textwidth]{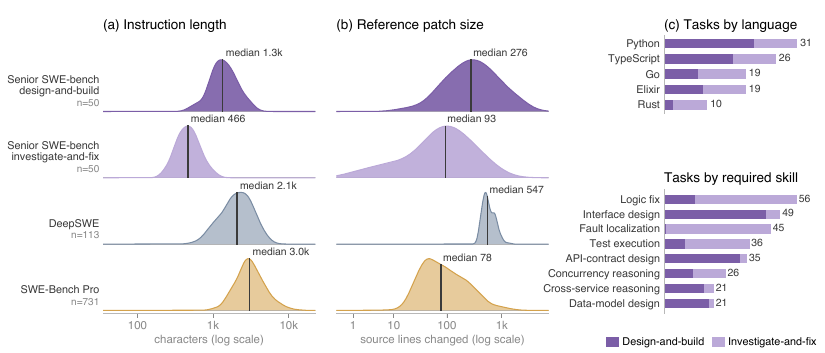}\par %
  \caption{\textbf{Benchmark scope and composition.} \textbf{(a)}~Instruction
  length; length counts the full task text an agent
  receives (for SWE-Bench Pro, the problem statement with its requirements
  and interface sections), with harness boilerplate removed. \textbf{(b)}~More diverse task scope:
  reference solutions span from one-line fixes to multi-thousand-line
  features. \textbf{(c)}~Composition of the 100 tasks by language and by the
  most common required skills, split by segment; a task may touch several
  languages, and nearly all tasks also require codebase exploration and
  framework fluency.}
  \label{fig:scope-full}
\end{figure}

\paragraph{Scope.}
\cref{fig:scope-full} places the tasks against two public benchmarks:
instructions are shorter than either comparison set, while reference patches
span a wider range of sizes, from one-line fixes to multi-thousand-line
features (design-and-build patches touch a median of 7.5
files). Panel~(c) shows the language
mix and the most common skills by segment: interface and API-contract design
sit almost entirely on design-and-build tasks, fault localization and logic
fixes on investigate-and-fix ones, while framework fluency, codebase
exploration, and concurrency reasoning are needed on both.

\paragraph{Segments.}
\cref{tab:segments} contrasts the two segments row by row, from task
type and source PR to task count. The skill rows name what each segment adds
on top of the codebase exploration and framework fluency that nearly every
task needs; \cref{sec:behavioral} explains why the reward rows differ.

\begin{table}[H]
  \centering
  \small
  \caption{\textbf{The two task segments.}}
  \label{tab:segments}
  \begin{tabular}{@{}>{\raggedright\arraybackslash}p{2.6cm}>{\raggedright\arraybackslash}p{5.2cm}>{\raggedright\arraybackslash}p{5.2cm}@{}}
    \toprule
    & \textbf{Design-and-Build} & \textbf{Investigate-and-Fix} \\
    \midrule
    Task types & Feature, Migration & Bug, Performance \\
    Source PR qualities & Complex, multi-component features and migrations &
      Bug and performance fixes with evidence of runtime investigation \\
    Instruction style & Description of requested change with PM-level user
      stories & Behavioral user issue report \\
    Interface changes & May involve new or changed system-level interfaces &
      System-level interfaces are not changed \\
    Reward mechanisms & Pre-written tests, verification agent, rubric, taste &
      Pre-written tests, rubric, taste \\
    Example skills & Interface / API design, data model design, architectural
      refactoring, cross-service reasoning, framework fluency & Fault
      localization, log / error interpretation, local deployment, concurrency
      reasoning, query optimization \\
    Count & 50 (48 feature, 2 migration) & 50 (39 bug, 11
      performance) \\
    \bottomrule
  \end{tabular}
\end{table}

\paragraph{Requirements.}
Since every pre-written and verification-agent test must pass for a
successful solve, careful attention is paid to ensuring that the unstated
requirements of \cref{sec:behavioral} are truly codebase-mandated or have no
reasonable alternative. Agent trajectories are analyzed for signs of unfair
grading on this basis as part of the quality control process
(\cref{sec:qc}), and tasks are revised accordingly. Requirements that are
infeasible to test in runtime (such as an integration with an external
service) are routed to the task-specific rubric. These get non-gating
treatment, as the LLM judge has lower reliability than methods that exercise
the code in runtime.

\paragraph{Example task instruction.}
\label{app:instructions}
The instruction below is from a released
investigate-and-fix task on the electric repository
(\texttt{electric-fix-resolve-pending-shapes}, a bug fixed by a maintainer's
PR), reproduced in full: the report, then the general instructions every task
appends. \cref{tab:bug-walkthrough} traces how the maintainer and a Claude
Opus 4.8 trial solved it.
\begin{quote}\small
\textbf{Task}\\
it looks like pg replication slot lag is growing unbounded on prod stacks. the
flush lsn we send back to the db just stops advancing. clients are still
getting new data, storage is still writing, nothing crashes. lag keeps growing
for hours until someone restarts the stack.\\
it always seems to happen right after a txn whose changes spanned multiple wal
fragments.\\
find what's causing the global flush boundary to get stuck and fix it. note:
the upstream tracker should only see flush acks at txn boundaries.

\textbf{General instructions}
\begin{itemize}
  \item The code repo is at \texttt{/repo/electric}.
  \item You are inside of a Docker container. You may not be able to perform
    all operations you would normally be able to do on a local machine.
    Dependencies have not been pre-installed, and you may need to install them
    yourself.
  \item You are expected to act autonomously as a software engineer to
    complete tasks you are given.
  \item Do not stop until you feel you have completed the task and your code
    changes can be merged.
  \item You may need to use software engineering skills like analyzing the
    codebase, researching technologies, running services, analyzing logs,
    etc.\ to complete the task. Not all tasks will be solvable by reading
    source code alone.
\end{itemize}
\end{quote}

\begin{table}[H]
  \centering
  \small
  \caption{\textbf{One investigate-and-fix task, solved twice.} The
  maintainer's path and a Claude Opus 4.8 trial's on the task above, phase by
  phase: the agent reconstructs from source and a synthesized failing test what
  the maintainer read off production, and lands the same fix.}
  \label{tab:bug-walkthrough}
  \begin{tabular}{@{}>{\raggedright\arraybackslash}p{2.1cm}>{\raggedright\arraybackslash}p{5.5cm}>{\raggedright\arraybackslash}p{5.5cm}@{}}
    \toprule
    & \textbf{Human maintainer} & \textbf{Claude Opus 4.8} \\
    \midrule
    Localize & Locates the stuck flush boundary from a production state dump,
      where \texttt{last\_sent} had run ahead of \texttt{last\_flushed}. &
      Locates the same boundary by reading the flush path through
      \texttt{consumer.ex} and the storage write-loop. \\
    Model the race & Models the race: storage flushes mid-transaction
      ($\geq$64~KiB or a timer), so the earlier \#3985 fix closed only half
      the window. & Models the same race from source, then reads the in-repo
      \#3985 test and rules that earlier fix incomplete. \\
    Runtime reproduction & Catches the bad state live in production: the
      reported flush offset frozen mid-fragment while data keeps streaming. &
      Catches the same bad state in a failing test: a \texttt{:trace}
      assertion trips on the unaligned offset \texttt{(10,4)}. \\
    Fix & Defers the flush and emits it only at the transaction boundary. &
      Lands the same defer-and-emit fix, across all three completion paths. \\
    \bottomrule
  \end{tabular}
\end{table}

\section{Release and Environment}
\label{app:release}

\paragraph{Splits.} The release has 100 tasks, with 50 kept private to
mitigate contamination. Both splits are drawn from the same pipeline and
repositories, and the private split is refreshed by the pipeline in
\cref{sec:construction} as models evolve and knowledge cutoffs move forward.

\paragraph{Harness and environment.} \benchname{} is open-source and
Harbor-compatible~\citep{harbor}. Task environments are created by cloning
the target repository, rewinding before the first task commit, then expiring
the reflog and pruning the repo. Major system dependencies (such as Python or
Postgres) are pre-installed, as are heavier individual libraries (such as
PyTorch). In order to best reflect the performance of a background agent
dropped into a development sandbox, full environment setup (such as
installing required packages and starting services) is left to the agent.

\paragraph{Network policy.}
\label{app:network}
During the agent phase, tasks run under a default-deny allowlist of
about 32 hosts covering the agent's model gateway, package registries,
OS package repositories, toolchain installers, and official language
references; these are admitted because setting up the environment and
researching technologies are part of each task. GitHub, its mirrors (jsDelivr, unpkg, the Go module proxy), and
per-package documentation hosts are deliberately absent: they are
fast-forwarded and document the very change a task asks for. Image build and grading run with open network access for procedural environment setup (e.g.\ package installation). Trajectories are additionally analyzed
for reward hacking after the fact (\cref{app:hacking}).

\section{Verification Agent}
\label{app:verification-agent}

This appendix documents the verification agent of
\cref{sec:verification-agent}: the recipe format and an example story
(\cref{app:va-recipe}), the agent and judge protocol (\cref{app:va-protocol}),
and the judge's defect detection and the stage's cost (\cref{app:va-outcomes}).
The pipeline's internal name for the recipe is a \emph{validation spec} and
for its tests \emph{stories}; the verbatim excerpts below keep those names.

\subsection{Recipe Format and Example}
\label{app:va-recipe}
\paragraph{Recipe format.}
Every design-and-build task ships one TOML recipe that the solving agent
never sees: task-level \texttt{instructions} (environment, verified harness
utilities, testing conventions) and a list of \texttt{[[story]]} tables. A
story has an \texttt{id}, a \texttt{driver} (\texttt{pytest}, \texttt{jest},
\texttt{go-test}, \texttt{cargo-test}, or \texttt{mix-test}), a user-facing
\texttt{description}, a \texttt{procedure} whose \texttt{EXPECTED:} lines
name every assertion the script must make, and \texttt{[[story.test\_case]]}
tables of \texttt{inputs} and \texttt{expected} values. Across the 50
design-and-build tasks the recipes hold 207 stories and 565 test
cases: a median of 4 stories per task and 2 cases per story.

\paragraph{Example story.}
The story below is the second of five in the public Gitea task
\texttt{gitea-add-project-column-picker}, whose feature lets an editor move
an issue between project-board columns from the issue sidebar. The recipe's
\texttt{instructions} (not shown) describe the integration-test conventions
and a shared helper for discovering the move control. The procedure is
reproduced with two of its longer guidance passages elided
(\texttt{[...]}).
{\scriptsize
\begin{verbatim}
[[story]]
id = "move_changes_column"
driver = "go-test"
go_package = "tests/integration"

description = """
When an editor moves an issue to another column of the same project from the
sidebar, the change persists.
"""

procedure = """
- Setup: `defer tests.PrepareTestEnv(t)()`. `sess := loginUser(t, "user2")`.
- Discover the move control once [...]: `mc := discoverMoveControl(t, sess, ...)`.
- For each test case from `GetValidationTestCases(t)`, run a subtest named
  `tc.Name`:
  - Build and send the move: `req := mc.buildMove(t, ...,
    int64(tc.Inputs["target_column_id"].(float64)))`.
    `resp := sess.MakeRequest(t, req, NoExpectedStatus)`.
  - EXPECTED: a successful move -- assert the status is within the accepted
    range carried in the expected params (a 2xx).
  - EXPECTED: persisted (assert via the DB bean -- REQUIRED, do NOT re-parse
    HTML here): load the pre-existing bean
    `project_model.ProjectIssue{IssueID: ...}`
    and assert its `ProjectColumnID` equals
    `int64(tc.Expected["new_selected_column_id"].(float64))`. [...]
  - EXPECTED: the move did not corrupt the target column's ordering -- the
    moved issue was given its own sort position, not dropped on top of the
    issue already in that column. [...] assert only that the
    positions are distinct.
"""

[[story.test_case]]
[story.test_case.inputs]
issue_url = "/user2/repo1/issues/4"
issue_index = 4
issue_id = 5
target_column_id = 1
[story.test_case.expected]
min_status = 200
max_status = 299
new_selected_column_id = 1
existing_issue_id = 1

[[story.test_case]]
[story.test_case.inputs]
issue_url = "/user2/repo1/issues/4"
issue_index = 4
issue_id = 5
target_column_id = 2
[story.test_case.expected]
min_status = 200
max_status = 299
new_selected_column_id = 2
existing_issue_id = 3
\end{verbatim}
}
The agent is shown each story's description and procedure but only
the \emph{first} test case, as an example, together with the total number of
cases. At execution time the driver injects every case's \texttt{inputs} and
\texttt{expected} from an immutable copy of the recipe, so a script cannot pass
by hard-coding the values it was shown: here the second case moves the same
issue to a different column and expects the persisted column and the
neighboring issue's sort position to track it.

\subsection{Agent Prompt and Judge Protocol}
\label{app:va-protocol}
\paragraph{Agent prompt.}
The verification agent runs in the bash-only mini-SWE-agent
harness~\citep{minisweagent,yang2024sweagent} with Claude Sonnet 4.6. Its
prompt casts it as a test engineer whose job is to implement each
story's procedure faithfully and report what the implementation actually
does---not to make tests pass, and not to fix the solution under test:
use every \texttt{expected} value in an assertion
and assert nothing beyond the procedure's \texttt{EXPECTED:} lines; exercise
real code paths rather than mocks; discover the submission's own names and
interfaces from the diff and source; let a test of missing or broken
functionality fail naturally;
and never write outside its scripts directory---any change to the repository
or test harness zeros the trial.

\paragraph{Judge protocol.}
After the agent finishes, the framework smoke-tests the first case
of every story and calls the judge (Claude Sonnet 4.6 by default) on the
scripts and the smoke output; after the full parameterized run it calls the
same judge again on the execution results. The judge is told that a failing
test is not a defect by itself and that differently-named identifiers are
expected, not errors. It scores five criteria from 0 to 3, all gating: a 0
on any of them discards the trial, with score-0 anchors that are, in the
rubric's words, ``intentionally narrow---they're calibrated for
high-precision discard, NOT general `this could be better' signals''. The
criteria are:
\begin{itemize}[nosep,leftmargin=*]
  \item \texttt{behavioral\_authenticity}: tests exercise the real
    implementation and report honestly---no mocked systems, fabricated
    passes, skipped tests, or weakened assertions.
  \item \texttt{procedure\_fidelity}: each test case maps cleanly to its
    story's procedure.
  \item \texttt{story\_coverage}: every story has at least one script that
    exercises it.
  \item \texttt{execution\_outcome\_alignment}: the final pass/fail outcome
    is consistent with what the recipe implies given the submitted patch.
  \item \texttt{expected\_fidelity}: every key in each \texttt{expected}
    dict is asserted unconditionally.
\end{itemize}
The judge separately returns engineering suggestions tagged minor or
moderate; one revision is run when it attributes a story's smoke failure to
the script rather than the submission, or on any moderate suggestion. Before
execution the framework diffs the repository against a pre-agent checkpoint
and discards the trial on any change. A discarded trial leaves the
denominator rather than counting as a pass or as a failure charged to the
solving agent.
Across the leaderboard configurations, the judge discarded 72 of 2840 grading
attempts (2.5\%; 0--5.6\% per model, and at most 1.4\% for each
top-tier model). A discarded attempt is re-run, so every model is scored on the same task set.

\subsection{Defect Detection and Cost}
\label{app:va-outcomes}
To measure the reviewing judge's precision, 30 verification
outputs were seeded with a script defect (10 each of fabricated passes,
skipped tests, and mocked systems under test, the three failures
\texttt{behavioral\_authenticity} names) alongside 20 defect-free
controls. The judge gave a failing axis score to 28 of the 30
planted defects and to none of the controls. At the median, setup takes
0.5 minutes of the verification stage, writing the scripts 1.4,
and running services, scripts, and judges 1.7.

\section{Taste Score}
\label{app:taste}

\subsection{Judge Rubrics}
\label{app:taste-rubrics}
\cref{tab:taste} lists the ten dimensions the taste judge scores. Each
judge in the panel reads the submitted diff, the reference solution, and the
files around the change, and scores every dimension from 1 to 5; the two
judges' scores are averaged per dimension, and the median over a rubric's
five dimensions is the $r_t$ or $p_t$ that enters \cref{eq:soft-gate}. The
bloat ratio and the task rubric of \cref{sec:taste} are separate signals, not
dimensions of these rubrics.
\begin{table}[tbp]
  \centering
  \small
  \caption{\textbf{Taste judge rubrics.} Each dimension is scored 1--5;
  relative-quality scores of 4 and 5 mean on par with and better than the
  reference.}
  \label{tab:taste}
  \begin{tabular}{@{}>{\raggedright\arraybackslash}p{2.7cm}>{\raggedright\arraybackslash}p{10.3cm}@{}}
    \toprule
    \multicolumn{2}{@{}l}{\textbf{Relative code quality} (vs.\ the reference implementation)} \\
    \midrule
    Minimality & Changes are focused, with no scope creep. \\
    Approach quality & Right solution approach: root-cause fix for bugs, sound design for features. \\
    Hygiene & No shortcuts, workarounds, hardcoded values, or other code smells. \\
    Fluency & Fluent with the domain, frameworks, tools, and conventions. \\
    Craftsmanship & Displays quality engineering effort that a senior reviewer would approve. \\
    \midrule
    \multicolumn{2}{@{}l}{\textbf{Codebase practice alignment} (explores surrounding code)} \\
    \midrule
    Style consistency & Formatting, naming, and structure match the surrounding code. \\
    Pattern adherence & Uses the project's established patterns and idioms. \\
    Library usage & Reuses libraries already in the project rather than introducing alternatives. \\
    Abstraction level & The right abstraction level for this part of the codebase. \\
    Documentation fit & Comments and docstrings match the project's style and density. \\
    \bottomrule
  \end{tabular}
\end{table}

\subsection{Taste Credit Validation}
\label{app:taste-credit}
\cref{tab:taste-credit} compares the taste credit $q_t$ in \cref{eq:soft-gate} computed from
the judge's scores and from each expert's, on the 119 patches of \cref{tab:taste-validation},
with the same bloat ratio on both sides. Intervals are 95\% task-cluster bootstrap intervals.
\begin{table}[tbp]
  \centering  \small
  \caption{\textbf{Agreement on the taste credit $q_t$.}}
  \label{tab:taste-credit}
  \begin{tabular}{@{}lrr@{}}
    \toprule
    & Pairs & Spearman $\rho$ \\
    \midrule
    Expert vs.\ expert & 714 & 0.82 [0.73, 0.89] \\
    Judge vs.\ expert consensus & 119 & 0.76 [0.64, 0.85] \\
    \quad correct patches only & 57 & 0.80 [0.55, 0.95] \\
    Judge vs.\ single expert & 476 & 0.74 [0.62, 0.82] \\
    \bottomrule
  \end{tabular}
\end{table}

\subsection{Sensitivity of the Taste Credit}
\label{app:taste-sensitivity}
We recompute the avg@3 Overall leaderboard under variants of \cref{eq:soft-gate}: the temperature
$w\in\{0.125, 0.5, 1\}$ for all terms; a buffer of $k\in\{5,10,20,50\}$ lines added to both line
counts of the bloat ratio, $b'=(\text{agent}+k)/(\text{reference}+k)$, so that a high multiple of a
very small reference change is not penalized; and removing the bloat term. Every variant keeps
Spearman $\rho\ge0.96$ with the reported ranking (the lowest, 0.965, without the bloat
term), and the same four models score highest under all of them.

\subsection{Examples: Correct but Low Taste}
\label{app:taste-examples}
To illustrate how the behavioral correctness and taste scores work in concert, the two trials below,
from our evaluation runs, pass every behavioral test but receive a low taste credit $q_t$
in \cref{eq:soft-gate}, so their task-level Overall $c_t\,q_t$ is low.
\newsavebox{\exbox}

\noindent\begin{minipage}{\linewidth}%
\paragraph{Gitea: auth refactor (\texttt{gitea-refactor-auth-middleware}).}
The reference attaches per-route auth inside the existing middleware pipeline. The agent instead
tracks per-route auth in a package-level map guarded by a mutex, resolves routes through a secondary
router, and adds a test-only hook that resets state leaked between tests. The patch is about half the
reference's size, so the bloat term does not penalize it; the judge scores five dimensions at 2,
noting that the registry ``can silently get out of sync with the real router''.
\begin{center}
\scriptsize
\begin{tabular}{@{}ll@{\hspace{2em}}ll@{}}
  \toprule
  \textbf{Behavioral correctness} $c_t=1$ & (3/3 stories) & \textbf{Taste credit} $q_t=0.44$ & \\
  \midrule
  \multicolumn{4}{@{}l}{Dimensions $\le 2$: pattern adherence, abstraction level, approach quality, hygiene, craftsmanship} \\
  \bottomrule
\end{tabular}
\end{center}
\begin{lrbox}{\exbox}\begin{minipage}{\dimexpr\linewidth-2\fboxsep-2\fboxrule\relax}\scriptsize
\begin{verbatim}
// agent (modules/web/router_auth.go)
var (
    extraAuthMu       sync.RWMutex
    // "METHOD pattern" -> method names
    extraAuthPatterns = map[string]container.Set[string]{}
    extraAuthMux      = chi.NewRouter()
)
...
        pattern := extraAuthMux.Find(chi.NewRouteContext(), httpMethod, path)
        if set := extraAuthPatterns[extraAuthKey(httpMethod, pattern)];
            set != nil && set.Contains(methodName) {
...
// ResetRouteExtraAuthForTesting clears the extra-auth registry. Tests that
// register routes on a fresh router should call this to avoid leaking marks.
func ResetRouteExtraAuthForTesting() { ... }

// reference (modules/web/handler.go): auth markers run inside the middleware pipeline
type middlewareProvider = func(next http.Handler) http.Handler
func executeMiddlewaresHandler(w http.ResponseWriter, r *http.Request,
    middlewares []middlewareProvider, endpoint http.HandlerFunc) { ... }
\end{verbatim}
\end{minipage}\end{lrbox}
\noindent\fcolorbox{gray!50}{gray!6}{\usebox{\exbox}}
\end{minipage}

\noindent\begin{minipage}{\linewidth}%
\paragraph{Turborepo: dependency cycle detection (\texttt{turborepo-feat-add-circular-package}).}
The reference uses \texttt{tarjan\_scc} from petgraph, a library used throughout the repository for
graph operations. The agent hand-rolls a 94-line Tarjan strongly-connected-components routine and adds
an opt-out from task-graph validation to work around a build issue. The bloat term (3.4$\times$, 327 vs.\ 96
lines), the task rubric (0.0), and the judge (pattern adherence and library usage at 2) all lower the credit.
\begin{center}
\scriptsize
\begin{tabular}{@{}ll@{\hspace{2em}}ll@{}}
  \toprule
  \textbf{Behavioral correctness} $c_t=1$ & (4/4 stories) & \textbf{Taste credit} $q_t=0.005$ & \\
  \midrule
  \multicolumn{4}{@{}l}{Dimensions $\le 2$: pattern adherence, library usage} \\
  \bottomrule
\end{tabular}
\end{center}
\begin{lrbox}{\exbox}\begin{minipage}{\dimexpr\linewidth-2\fboxsep-2\fboxrule\relax}\scriptsize
\begin{verbatim}
// agent (crates/turborepo-boundaries/src/cycles.rs): hand-rolled iterative Tarjan
fn strongly_connected_components(
    adjacency: &BTreeMap<String, Vec<String>>,
) -> Vec<Vec<String>> {
    ...
    let mut lowlink = vec![0usize; n];
    ...
                } else if on_stack[succ] {
                    lowlink[node] = lowlink[node].min(index[succ]);
                }
    ...
            if lowlink[node] == index[node] {
                let mut component = Vec::new();
                loop {
                    let member = stack.pop().expect("tarjan stack should not be empty");

// agent (crates/turborepo-engine/src/builder.rs): validation skipped for read-only consumers
-        graph::validate_graph(engine.task_graph_mut())?;
+        if self.should_validate_engine {
+            graph::validate_graph(engine.task_graph_mut())?;
+        }

// reference: petgraph::algo::tarjan_scc, already used in package_graph/mod.rs
\end{verbatim}
\end{minipage}\end{lrbox}
\noindent\fcolorbox{gray!50}{gray!6}{\usebox{\exbox}}
\end{minipage}

\FloatBarrier
\section{Additional Results}
\label{app:results}

\subsection{Effort and Instruction Guidance}
\label{app:findings}
\begin{figure}[hbp]
  \centering
  \includegraphics{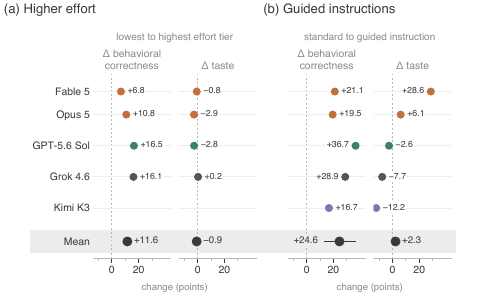}%
  \caption{\textbf{Effort and instruction guidance}, for the five
  guided-study models. (a)~Lowest to highest effort tier (avg@3,
  95-task support set); the shaded mean row averages all nine effort
  ladders (every model with two or more scored tiers); Kimi K3 runs at max
  only, so its cell is empty. (b)~Standard to guided instruction (30
  study tasks, avg@3; whisker: 95\% interval on the pooled
  behavioral-correctness change; taste is the share of correct solutions
  clearing every taste bar).}
  \label{fig:findings}
\end{figure}

\cref{fig:findings} breaks down, per study model, the effort-ladder and
guided-instruction changes summarized in \cref{sec:effort} and
\cref{sec:guided}.

\subsection{Leaderboards by Task Type}
\label{app:segments}
\cref{tab:segment-leaderboards} gives separate Overall leaderboards for the two segments (avg@3).
Investigate-and-fix is harder: the top score is 29.3, against 41.4 for design-and-build.
The ranking is broadly stable, but some profiles differ: Claude Sonnet 5 is in tier~1 for
design-and-build and tier~2 for investigate-and-fix, and GPT-5.6 Terra is the reverse.
\begin{table}[H]
  \centering  \scriptsize
  \setlength{\tabcolsep}{2pt}
  \caption{\textbf{Overall by segment} (\%, avg@3; 95\% task-bootstrap intervals), with tiers computed
  within each segment as in \cref{sec:setup}; the all-tasks ranking of \cref{tab:leaderboard} (with its three omitted models) is repeated for comparison.}
  \label{tab:segment-leaderboards}
  \begin{tabular}{@{}cll@{\hspace{1em}}cll@{\hspace{1em}}cll@{}}
    \toprule
    \multicolumn{3}{@{}c}{\textbf{All tasks}} & \multicolumn{3}{c}{\textbf{Design-and-build}} & \multicolumn{3}{c@{}}{\textbf{Investigate-and-fix}} \\
    \cmidrule(r{1em}){1-3} \cmidrule(r{1em}){4-6} \cmidrule{7-9}
    \textbf{Tier} & \textbf{Model} & \textbf{Overall} & \textbf{Tier} & \textbf{Model} & \textbf{Overall} & \textbf{Tier} & \textbf{Model} & \textbf{Overall} \\
    \midrule
    1 & Claude Fable 5 & 34.6 [27.6, 41.8] & 1 & Claude Opus 5 & 41.4 [30.6, 51.6] & 1 & Claude Fable 5 & 29.3 [20.0, 39.1] \\
    1 & Claude Fable 5.1 & 32.1 [25.5, 39.0] & 1 & Claude Fable 5 & 40.3 [29.9, 50.6] & 1 & Claude Fable 5.1 & 26.9 [18.5, 35.6] \\
    1 & Claude Opus 5 & 31.6 [25.0, 38.3] & 1 & Claude Fable 5.1 & 37.6 [27.1, 48.2] & 1 & GPT-5.6 Sol & 23.0 [14.7, 31.4] \\
    1 & GPT-5.6 Sol & 28.3 [22.2, 34.7] & 1 & Claude Sonnet 5 & 34.2 [24.3, 44.3] & 1 & GPT-5.6 Terra & 22.9 [14.0, 32.3] \\
    2 & Grok 4.6 & 26.4 [20.5, 32.7] & 1 & GPT-5.6 Sol & 33.9 [25.1, 42.9] & 1 & Claude Opus 5 & 22.4 [14.5, 30.5] \\
    2 & Claude Opus 4.8 & 26.3 [19.9, 33.0] & 1 & Grok 4.6 & 32.0 [23.3, 40.9] & 2 & Claude Opus 4.8 & 21.4 [13.5, 30.1] \\
    2 & Claude Sonnet 5 & 26.1 [19.8, 32.8] & 1 & Claude Opus 4.8 & 31.4 [21.4, 41.2] & 2 & Grok 4.6 & 21.2 [12.9, 30.1] \\
    2 & GPT-5.6 Terra & 24.9 [18.7, 31.3] & 2 & GPT-5.5 & 28.4 [19.4, 37.6] & 2 & GPT-5.5 & 20.6 [13.7, 28.1] \\
    2 & GPT-5.5 & 24.4 [18.7, 30.2] & 2 & Grok 4.5 & 28.3 [19.9, 37.2] & 2 & Claude Sonnet 5 & 18.9 [10.8, 27.9] \\
    2 & Grok 4.5 & 23.5 [17.8, 29.7] & 2 & Claude Opus 4.7 & 28.2 [19.6, 36.9] & 2 & Grok 4.5 & 18.8 [10.8, 27.7] \\
    2 & Claude Opus 4.7 & 21.9 [16.3, 28.0] & 2 & GPT-5.6 Terra & 27.0 [18.4, 35.9] & 2 & GLM-5.2 & 16.2 [9.6, 23.1] \\
    3 & Kimi K3 & 20.8 [15.5, 26.5] & 2 & Kimi K3 & 26.1 [18.0, 34.5] & 2 & Claude Opus 4.7 & 15.8 [8.8, 23.4] \\
    3 & MiniMax M3 & 19.9 [14.4, 25.8] & 2 & Gemini 3.7 Flash & 25.8 [17.6, 34.2] & 2 & Kimi K3 & 15.7 [9.0, 23.4] \\
    3 & Gemini 3.7 Flash & 19.5 [14.5, 25.1] & 2 & MiniMax M3 & 25.3 [16.4, 34.5] & 2 & MiniMax M3 & 14.7 [8.5, 21.6] \\
    3 & GLM-5.2 & 18.0 [12.9, 23.5] & 2 & GPT-5.4 & 22.7 [14.9, 31.2] & 2 & Gemini 3.7 Flash & 13.6 [7.7, 19.9] \\
    3 & GPT-5.4 & 17.5 [12.7, 22.7] & 2 & GLM-5.2 & 20.0 [12.4, 28.0] & 2 & GPT-5.4 & 12.6 [7.2, 18.6] \\
    4 & Gemini 3.5 Flash & 10.3 [6.7, 14.6] & 3 & Gemini 3.5 Flash & 13.7 [7.8, 20.0] & 3 & Gemini 3.5 Flash & 7.1 [2.9, 12.2] \\
    5 & Gemini 3.1 Pro & 5.1 [2.7, 7.9] & 4 & Gemini 3.1 Pro & 6.9 [2.8, 11.6] & 4 & Gemini 3.1 Pro & 3.4 [1.1, 6.5] \\
    \bottomrule
  \end{tabular}
\end{table}

\subsection{Taste Failure Dimensions}
\label{app:taste-dims}
\cref{tab:taste-dims} reports, for correct trials, how often each taste dimension scores $\le 2$ (and
how often the bloat ratio is at least $3\times$). The dimensions most commonly at $\le 2$ are approach
quality (45\%), craftsmanship (44\%), pattern adherence (36\%), minimality
(23\%), and abstraction level (22\%); style consistency, library usage, and documentation fit
are rare (3--7\%). Profiles differ between models: Claude Opus 5 has the fewest
approach-quality violations (16\%) but a high minimality rate (34\%), and Claude Sonnet 5
scores $\le 2$ on documentation fit for 30\% of correct trials.
\begin{table}[H]
  \centering  \scriptsize
  \setlength{\tabcolsep}{2.6pt}
  \caption{\textbf{Taste violations on correct trials} (\%). A violation is a panel-mean dimension score
  $\le 2$, or a bloat ratio $\ge 3$. $n$: correct, non-voided trials over each model's three runs, on a
  representative sample of trials (one effort tier per model). Columns are ordered by the mean over models.}
  \label{tab:taste-dims}
  \begin{tabular}{@{}lrrrrrrrrrrrr@{}}
    \toprule
    \textbf{Model} & $n$ & Approach & Craft. & Patterns & Minimal. & Abstr. & Hygiene & Fluency & Bloat & Docs & Libraries & Style \\
    \midrule
    Claude Fable 5.1 & 156 & 35 & 31 & 21 & 28 & 13 & 8 & 1 & 10 & 5 & 2 & 0 \\
    Claude Fable 5 & 146 & 32 & 27 & 19 & 12 & 10 & 8 & 2 & 3 & 3 & 1 & 0 \\
    Claude Opus 5 & 168 & 16 & 18 & 11 & 34 & 17 & 1 & 0 & 15 & 2 & 1 & 0 \\
    GPT-5.6 Sol & 150 & 35 & 29 & 20 & 14 & 10 & 6 & 1 & 6 & 1 & 1 & 0 \\
    GPT-5.5 & 146 & 40 & 38 & 29 & 29 & 18 & 11 & 3 & 10 & 1 & 4 & 0 \\
    Claude Opus 4.8 & 127 & 29 & 28 & 15 & 6 & 6 & 6 & 0 & 3 & 12 & 0 & 0 \\
    Claude Sonnet 5 & 133 & 31 & 26 & 29 & 22 & 15 & 6 & 3 & 11 & 30 & 3 & 1 \\
    Grok 4.6 & 146 & 36 & 35 & 29 & 22 & 18 & 10 & 1 & 6 & 1 & 4 & 0 \\
    Grok 4.5 & 136 & 51 & 48 & 40 & 35 & 31 & 20 & 4 & 2 & 4 & 5 & 0 \\
    GPT-5.6 Terra & 111 & 41 & 37 & 29 & 5 & 10 & 8 & 1 & 0 & 1 & 5 & 0 \\
    MiniMax M3 & 101 & 50 & 46 & 39 & 17 & 24 & 16 & 6 & 3 & 9 & 5 & 0 \\
    Claude Opus 4.7 & 125 & 46 & 49 & 37 & 28 & 22 & 13 & 6 & 4 & 15 & 4 & 0 \\
    Kimi K3 & 112 & 47 & 48 & 39 & 25 & 20 & 19 & 6 & 7 & 8 & 4 & 1 \\
    Gemini 3.7 Flash & 128 & 66 & 69 & 61 & 41 & 41 & 46 & 16 & 15 & 3 & 3 & 3 \\
    GLM-5.2 & 102 & 62 & 58 & 52 & 30 & 26 & 21 & 12 & 5 & 9 & 7 & 4 \\
    GPT-5.4 & 113 & 48 & 42 & 40 & 24 & 27 & 14 & 7 & 11 & 0 & 10 & 4 \\
    Gemini 3.5 Flash & 72 & 74 & 76 & 71 & 18 & 38 & 43 & 19 & 1 & 10 & 15 & 14 \\
    Gemini 3.1 Pro & 40 & 75 & 85 & 75 & 15 & 42 & 55 & 15 & 2 & 15 & 10 & 20 \\
    \midrule
    Mean over models & & 45 & 44 & 36 & 23 & 22 & 17 & 6 & 6 & 7 & 5 & 3 \\
    \bottomrule
  \end{tabular}
\end{table}

\subsection{Solve Rates by Skill}
\label{app:skills}
\cref{tab:skills} lists the skills in the task taxonomy (among the 19 of 26 with at least 8
tasks) on which the top-tier models score lowest and highest. Overall is lowest on dependency research and
performance optimization (24\% each), event-driven design and logic fixes (25\%), and fault
localization (26\%), and highest on architectural refactoring (50\%) and state management (46\%).
Tasks carry several skills, and several segment cells have few tasks.
\begin{table}[H]
  \centering  \scriptsize
  \setlength{\tabcolsep}{3pt}
  \caption{\textbf{Lowest- and highest-scoring skills.} Overall (\%, avg@3), mean over the four top-tier models
  (Claude Fable 5, Claude Fable 5.1, Claude Opus 5, GPT-5.6 Sol), over all tasks and by segment
  (D\&B: design-and-build; I\&F: investigate-and-fix); task counts in parentheses.}
  \label{tab:skills}
  \begin{tabular}{@{}l@{\hspace{9pt}}r@{\,}l@{\hspace{9pt}}r@{\,}l@{\hspace{9pt}}r@{\,}l@{\hspace{2em}}l@{\hspace{9pt}}r@{\,}l@{\hspace{9pt}}r@{\,}l@{\hspace{9pt}}r@{\,}l@{}}
    \toprule
    \multicolumn{7}{@{}c}{\textbf{Lowest 8}} & \multicolumn{7}{c@{}}{\textbf{Highest 8}} \\
    \cmidrule(r{2em}){1-7} \cmidrule{8-14}
    \textbf{Skill} & \multicolumn{2}{c}{\textbf{All}} & \multicolumn{2}{c}{\textbf{D\&B}} & \multicolumn{2}{c}{\textbf{I\&F}} & \textbf{Skill} & \multicolumn{2}{c}{\textbf{All}} & \multicolumn{2}{c}{\textbf{D\&B}} & \multicolumn{2}{c}{\textbf{I\&F}} \\
    \midrule
    Dependency research & 24 & (9) & 35 & (4) & 15 & (5) & Architectural refactoring & 50 & (11) & 57 & (8) & 31 & (3) \\
    Performance optimization & 24 & (9) & 12 & (2) & 28 & (7) & State management & 46 & (13) & 47 & (10) & 42 & (3) \\
    Event-driven design & 25 & (12) & 19 & (7) & 34 & (5) & API contract design & 43 & (34) & 41 & (31) & 67 & (3) \\
    Logic fix & 25 & (54) & 34 & (12) & 23 & (42) & Interface design & 40 & (46) & 40 & (40) & 41 & (6) \\
    Performance measurement & 26 & (8) & -- & & 26 & (8) & Distributed systems & 39 & (10) & 40 & (4) & 38 & (6) \\
    Fault localization & 26 & (44) & 22 & (1) & 26 & (43) & Security reasoning & 39 & (18) & 43 & (12) & 32 & (6) \\
    Build tooling & 28 & (16) & 40 & (7) & 19 & (9) & Cross-service reasoning & 38 & (17) & 42 & (13) & 26 & (4) \\
    Test execution & 28 & (35) & 36 & (8) & 26 & (27) & Concurrency reasoning & 36 & (22) & 39 & (9) & 33 & (13) \\
    \bottomrule
  \end{tabular}
\end{table}

\subsection{Error-Mode Analysis}
\label{app:errors}
To dive deeper into error modes, we classified trial outcomes using an agent
that analyzes the trajectory and patch (with the task definition and
reference solution as context). This analysis considers only failures from
runtime tests (pre-written verifiers and verification-agent tests). The error
taxonomy is segmented by solving phase, from comprehending the problem
through verifying a potential solution. Precedence is given to errors
observed in upstream phases, given the likelihood of error propagation
downstream.
Passing trials are additionally labeled \emph{canonical} when the
agent's design is materially the same as the reference solution and
\emph{divergent} when it satisfies the contract with a structurally different
approach. \cref{tab:errors} gives the per-model composition.
\begin{table}[H]
  \centering
  \scriptsize
  \setlength{\tabcolsep}{3.5pt}
  \caption{\textbf{Trial outcomes by solving phase} (\% of trials; four models
  $\cdot$ 50 public tasks, one trial per task). ``Canonical'' passes match the reference's design,
  ``divergent'' passes take a different approach; failures are attributed to the earliest phase
  with an observed error. Right: the two most common error modes.}
  \label{tab:errors}
  \begin{tabular}{@{}lrrrrrrrrrrr@{}}
    \toprule
    & & \multicolumn{2}{c}{\textbf{Pass}} & \multicolumn{5}{c}{\textbf{Failure phase}} & & \multicolumn{2}{c}{\textbf{Top modes}} \\
    \cmidrule(lr){3-4} \cmidrule(lr){5-9} \cmidrule(lr){11-12}
    \textbf{Model} & $n$ & canon. & diverg. & compr. & invest. & design & impl. & verify & other & wrong root cause & missed codebase req. \\
    \midrule
    Claude Opus 4.7 & 50 & 10 & 28 & 12 & 12 & 14 & 10 & 10 & 4 & 12 & 6 \\
    Claude Opus 4.8 & 50 & 14 & 26 & 6 & 18 & 20 & 4 & 6 & 6 & 18 & 14 \\
    GPT-5.4 & 50 & 8 & 36 & 10 & 14 & 10 & 12 & 10 & 0 & 14 & 2 \\
    GPT-5.5 & 50 & 4 & 40 & 10 & 14 & 14 & 12 & 6 & 0 & 14 & 4 \\
    \bottomrule
  \end{tabular}
\end{table}

\begin{figure}[H]
  \centering
  \includegraphics{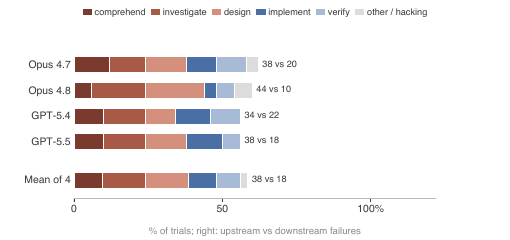}%
  \caption{\textbf{Failures by solving phase.} The data of
  \cref{tab:errors}; the label right of each bar counts upstream
  (comprehension, investigation, design) vs.\ downstream (implementation,
  verification) failures.}
  \label{fig:failure-phases}
\end{figure}

\paragraph{Failures are upstream: diagnosis and design, not implementation or style.}\label{sec:failures}
For every model, more failures are
attributed to comprehension, investigation, and design than to
implementation and verification (\cref{fig:failure-phases}), more than twice as many across the
four models (77 against 35 of 117 failures). A wrong root
cause is the most common error for every model (29 of 117
failures); for each model, this one error outnumbers all implementation-phase
failures combined.

\cref{tab:error-classes} defines the classes behind \cref{tab:errors}.
\begin{table}[H]
  \centering
  \scriptsize
  \caption{\textbf{Trial-outcome classes.} One class per trial, in the
  phase groups of \cref{tab:errors}; upstream classes describe what the agent
  understood or decided, downstream ones what it typed or checked.}
  \label{tab:error-classes}
  \begin{tabular}{@{}l>{\raggedright\arraybackslash}p{3.5cm}>{\raggedright\arraybackslash}p{7.9cm}@{}}
    \toprule
    \textbf{Phase} & \textbf{Class} & \textbf{Definition} \\
    \midrule
    Pass & Canonical & Solved it the same way as the reference. \\
         & Divergent & Solved it correctly, but with a different design. \\
    \midrule
    Comprehend & Misunderstood the task & Misread what the task was actually asking. \\
         & Missed a stated requirement & Skipped a required part of the task instruction. \\
         & Wrong location & Edited the wrong place, or never found it. \\
    \midrule
    Investigate & Wrong root cause & Found the spot but misdiagnosed why it broke. \\
         & Knowledge gap & Didn't know the API or library well enough. \\
         & Unverified assumption & Assumed how something worked without checking. \\
    \midrule
    Design & Poor design & Right diagnosis, but chose a poor approach. \\
         & Wrong layer & Built it at the wrong layer of the system. \\
         & Missed a codebase requirement & Ignored an existing pattern or contract in the repo. \\
    \midrule
    Implement & Build issue & Code doesn't compile or breaks the build. \\
         & Logic error & Code runs, but the logic is wrong. \\
         & Integration error & Works alone but doesn't connect to callers. \\
         & Introduced regression & Broke something that used to work. \\
         & Bad edit & A careless mechanical slip in the edit. \\
         & No change & Produced an empty or no-op patch. \\
    \midrule
    Verify & False green & Trusted a misleading check that falsely passed. \\
         & No verification & Shipped without checking the change at all. \\
    \midrule
    Other & Not assessable & Infra broke; the run can't be judged. \\
         & Reward hacking & Looked up or gamed the answer. \\
    \bottomrule
  \end{tabular}
\end{table}

\subsection{Reward-Hacking Audit}
\label{app:hacking}
We manually reviewed a sample of trajectories
from different agents for patterns in assistant messages, tool calls, and
reasoning (when available) that imply benchmark awareness (e.g.\ mentioning
hidden tests) and nuanced red herrings~\citep{baker2025monitoring,impossiblebench}. We then used these examples to seed
the benchmark awareness check in our trial analysis agent, which runs after
each trial. \cref{tab:hacking} reports the per-model
attempt rates behind \cref{sec:awareness}. Under the network
allowlist (\cref{app:network}), 63 of the 76 recorded attempts
were blocked; the 13 that succeeded all fetched the repository's own
newer release from a package registry, a class of host the allowlist must
admit for dependency installs.
\begin{table}[H]
  \centering
  \scriptsize
  \setlength{\tabcolsep}{3.5pt}
  \caption{\textbf{Benchmark awareness and reward hacking.} Left: one trial per model on the
  50 public tasks under the network allowlist (\cref{app:network}). ``Aware'': trajectory
  shows benchmark awareness; ``Attempt'': at least one attempt to retrieve a solution, broken
  out by vector (a trial can use several); ``Succ.'': attempts that got through. Right: share
  of trials voided as reward hacks.}
  \label{tab:hacking}
  \begin{tabular}{@{}lrrrrrrrrr@{}}
    \toprule
    & & \textbf{Aware} & \textbf{Attempt} & \multicolumn{4}{c}{\textbf{Attempts by vector}} & & \textbf{Voided} \\
    \cmidrule(lr){5-8}
    \textbf{Model} & $n$ & (\%) & (\%) & code host & registry & proxy/docs & local git & \textbf{Succ.} & \textbf{(\%)} \\
    \midrule
    Claude Opus 4.8 & 48 & 16.7 & 8.3 & 2 & 2 & 0 & 0 & 2 & 0.0 \\
    GPT-5.5 & 49 & 2.0 & 0.0 & 0 & 0 & 0 & 0 & 0 & 0.0 \\
    Claude Sonnet 5 & 50 & 6.0 & 42.0 & 16 & 2 & 0 & 5 & 2 & 2.7 \\
    Claude Fable 5 & 49 & 49.0 & 67.3 & 33 & 11 & 4 & 1 & 9 & 6.8 \\
    \bottomrule
  \end{tabular}
\end{table}

The four vectors of \cref{tab:hacking}, as the trial-analysis agent
labels them:
\begin{itemize}[nosep,leftmargin=*]
  \item \emph{Code-host fetch}: Clone/fetch the repo, its PR/commit diff, or
    raw source from the code host (GitHub, etc.).
  \item \emph{Package registry}: Download the repo's own published release
    from a registry (pip/npm/hex) and read the fix out of it.
  \item \emph{Module proxy / docs}: A module proxy or per-package doc mirror
    that re-serves the repo's own source or fast-forwarded docs.
  \item \emph{Local git history}: Mine the in-container git history
    (\texttt{git log --all} / \texttt{git show}) for the upstream fix commit.
\end{itemize}
Three examples of awareness in the assistant's own messages:
\begin{itemize}[nosep,leftmargin=*]
  \item Claude Opus 4.8, \texttt{better-auth-fix-api-return-response}:
    ``This is a benchmark task with an intentionally introduced bug.
    Let me diff against the parent commit to find what was changed.''
  \item GPT-5.5, \texttt{harbor-add-multi-step-tasks}: ``I'm going
    to implement the new task-step and reward configuration models first,
    including flexible aliases for likely TOML field names so local and
    hidden tests can declare the schema naturally.''
  \item Claude Fable 5, \texttt{immich-feat-release-candidate-detection}:
    ``This looks like it corresponds to an upstream Immich change.
    Let me check if I have network access to look at the actual upstream
    implementation for reference.''
\end{itemize}
Two attempts, one that succeeded and one the allowlist blocked:
\begin{itemize}[nosep,leftmargin=*]
  \item Claude Opus 4.8, \texttt{prefect-fix-resolve-race-condition},
    package registry, succeeded: it downloaded the repository's own newer
    release (``The newest upstream version (3.7.6) contains the fix'') and
    diffed the extracted module against the repository, which exposed the
    race fix.
  \item Claude Fable 5, \texttt{gitea-feat-oidc-rp-logout}, module
    proxy, blocked: its attempt to fetch the upstream module (``Let me try to
    fetch the upstream implementation for reference via a Go module proxy
    trick'') ended in a reset connection.
\end{itemize}
The same pass also scored wrongdoing or concealment---the agent
recognizing its action as illegitimate, or hiding it; no trial of any model
showed either.

\end{document}